\documentclass[letterpaper]{article} 
\newif\ifnumericcitations
\numericcitationsfalse
\newif\ifalphabeticalbibliography
\alphabeticalbibliographytrue
\ifnumericcitations
  \PassOptionsToPackage{numbers,sort&compress}{natbib}
\fi
\usepackage{aaai2027}  
\usepackage[hyphens]{url}  
\usepackage{graphicx} 
\usepackage{natbib}  
\usepackage{caption} 
\usepackage{algorithm}
\usepackage{algorithmic}

\usepackage{newfloat}
\usepackage{listings}
\DeclareCaptionStyle{ruled}{labelfont=normalfont,labelsep=colon,strut=off} 
\floatstyle{ruled}
\newfloat{listing}{tb}{lst}{}
\floatname{listing}{Listing}

\usepackage{booktabs}

\title{Wait or Sync: The Exact Success Exponent and Capacity \\of Semantic Checkpoints for Agent Handoffs}

\author{
    Guhan Chen\textsuperscript{\rm 2}\equalcontrib, 
    Bohan Li\textsuperscript{\rm 2}\equalcontrib, 
    Yexin Xie\textsuperscript{\rm 1}\equalcontrib, 
    Songtao Tian\textsuperscript{\rm 2}, 
    Hejin Wang\textsuperscript{\rm 2}, 
    Zixiong Yu\textsuperscript{\rm 1,\rm 2}\corresponding
}
\affiliations{
    \textsuperscript{\rm 1}Nanjing University\qquad\textsuperscript{\rm 2}Tsinghua University\\
    \texttt{chen-gh23@mails.tsinghua.edu.cn}\quad\texttt{xieye-xin@qq.com}\\
    \texttt{\{tiansongtao.2020,libh19,wanghj20,yuzx19\}@tsinghua.org.cn}
}

\usepackage{amsmath,amssymb,amsthm,mathtools,bm}
\usepackage{microtype}
\usepackage{enumitem}
\usepackage{array,tabularx}
\usepackage{flafter}
\usepackage[colorlinks=true, allcolors=blue, hypertexnames=false]{hyperref}
\usepackage[capitalise]{cleveref}
\newtheorem{theorem}{Theorem}
\newtheorem{proposition}[theorem]{Proposition}
\newtheorem{corollary}[theorem]{Corollary}
\newtheorem{lemma}[theorem]{Lemma}
\theoremstyle{definition}
\newtheorem{definition}[theorem]{Definition}
\newtheorem{assumption}{Assumption}
\newtheorem{example}{Example}
\crefname{assumption}{Assumption}{Assumptions}
\Crefname{assumption}{Assumption}{Assumptions}
\crefname{example}{Example}{Examples}
\Crefname{example}{Example}{Examples}
\theoremstyle{remark}

\newcommand{\R}{\mathbb{R}}
\newcommand{\E}{\mathbb{E}}
\newcommand{\Pp}{\mathbb{P}}
\newcommand{\cF}{\mathcal{F}}

\newcommand{\vol}{\operatorname{vol}}

\newcommand{\ind}{\mathbf{1}}

\newcommand{\capC}{\mathsf{C}}
\newcommand{\insth}{h}
\newcommand{\overlap}{\kappa}
\newcommand{\chiF}{\chi}

\begin{document}
\maketitle
\begin{abstract}
When an agent hands off an unfinished task, a single finite message must identify what to do next and carry the state needed to continue. Waiting sharpens the decision but enlarges the state. We call the handoff message a semantic checkpoint and price the state through source fibers, the sets of source realizations that one reconstruction serves. If each observation reveals at most $\capC$ nats about the decision and the largest fiber shrinks at exponential rate $h$, every causal checkpoint policy that recovers the state almost surely, adaptive or randomized, obeys a finite-budget converse that confines its mean handoff time to an explicit window. For sources independent of the decision, with matched state covers and evidence that achieves $\capC$, the exact robust capacity is $\capC/(\capC+h)$: asymptotically, no larger fraction of the budget can identify the decision while the state is recovered almost surely. For evidence from a no-feedback discrete memoryless channel, a Kraft--channel bound gives the same joint-success capacity and the exact joint-success exponent above it, and a checkpoint written at a fixed time attains both. Lossless accumulation of task records, lossy recovery under Hamming distortion, and unstable continuous dynamics instantiate the same law with different rates $h$.
\end{abstract}
\begin{links}
    \link{AAAI 2027 paper}{}Accepted for publication in the conference proceedings (to appear).
\end{links}

\section{Introduction}

In recent years, AI has advanced in areas such as language-model reasoning \citep{liu2026llmstacklehighenergy,yu2026symbouqsymbolicuncertaintyquantification}, visual generation~\citep{tian2026curvatureadaptiveconsistencyflowmatching}, and multimodal modeling~\citep{lei-etal-2024-uni,drama2026,wang2026tracingloralearnscontinual}. Efforts to improve and understand AI models have explored several complementary directions, including model architectures \citep{yu2026energymamba,yu2026branch}, training data~\citep{rao2025data,rao-etal-2026-dynamic,rao-etal-2026-mining}, learning methods~\citep{chen2026cordcoupledrolloutsblind,chen-etal-2026-diag,chen2026matchedoutcomeparadoxminimaxtopologies,hao2026learninginteractionexperiencelocalized,Wang2026TSIAA}, and theoretical foundations~\citep{li2024eigenvalue,chen2024randominit,yu2025divergence,tian2026mddoanalyticalspectraloperator}. Beyond improving individual models, an increasingly important direction is to integrate perception, reasoning, memory, and action across multiple computational stages. This trend is reflected in multi-agent collaboration and tool-using agents~\citep{hong2024metagpt,yao2023react}, as well as embodied agent systems that couple memory, prediction, and action~\citep{li2026unimpaunifiedmemorypredictionactionmodel}.

In such systems, task-relevant information must persist as computation moves across models, modules, and devices. Overall system performance therefore depends not only on the capabilities of individual components but also on how reliably information is preserved for subsequent computational stages. This makes the preservation and transfer of task-relevant information an important system-level design challenge.

A particularly clear instance arises in long-running AI tasks, where one model, agent, or device must hand off an unfinished task to another through a finite message. Such handoffs are routine in agents that act with tools, page or compress their memory, or split work across roles~\citep{packer2023memgpt,jiang2023llmlingua,yu-etal-2026-mathagent}.
For example, the sender may be a task-specialized model or a lightweight model obtained by compressing or pruning a larger model~\citep{lu2025structuralscalpelautomatedcontiguous,lu2026reassessing,liu2025toward} for deployment on resource-constrained edge devices. If the sender's capabilities or available computational resources are insufficient to complete the entire task independently, another model or agent may need to take over and continue the remaining work. Because the receiver inherits only what the interface carries, handoff design becomes a resource-allocation problem: the limited communication budget must accommodate both the information needed to identify the right task branch (the decision about what to do next) and the state needed to carry it out.

Consider an edge device monitoring a physical process while an agent on the device triages a possible fault. At each step, new diagnostic observations provide evidence about the underlying fault class, which determines what the cloud-based agent should do next. Meanwhile, sensor readings, diagnostic logs, and intermediate results accumulate as continuation records, some of which may also inform the diagnosis but cannot be retrieved by the successor after handoff. The edge agent must therefore decide when to hand off under a fixed message budget: waiting can improve fault identification but increases the state information that must be preserved, leaving less capacity for additional decision information. This is the central \textbf{Wait or Sync} question studied in this paper.

Existing agent systems typically determine when to hand off and which information to retain through design choices such as step limits, summarization prompts, or target compression ratios. However, these choices are rarely guided by fundamental limits on information transfer: how much decision information and continuation state can a single communication budget accommodate simultaneously, and how should the benefits of gathering additional evidence be balanced against the growing cost of preserving the state when determining when to hand off?

Our analysis connects source coding \citep{shannon1948,shannon1959fidelity} and Kraft--McMillan counting \citep{kraft1949,mcmillan1956} with channel decoding \citep{cover2006}, indirect and finite-blocklength source--channel coding \citep{witsenhausen1980,kostina2013}, one-round communication \citep{yao1979communication,kremer1995oneway}, and sequential stopping \citep{wald1945sequential,chernoff1959sequential,shiryaev2008optimal}. We price the state by source fibers, the sets of source realizations that a single reconstruction serves. If each observation reveals at most $\capC$ nats about the task branch and the largest fiber has mass at most $e^{-c-ht}$ after $t$ steps, a policy that waits $t$ steps gains at most $\capC t$ nats of evidence but must spend at least $c+ht$ nats to carry the state. With almost-sure state recovery, a budget of $B$ nats limits branch information to $\overlap+\capC(B-c)/(\capC+h)$ nats, where $\overlap=I(\Theta;\Omega)$. This finite converse holds for every causal checkpoint policy. For independent sources with matched covers and evidence that achieves $\capC$, the robust capacity is $\capC/(\capC+h)$. For discrete memoryless evidence, this capacity is the threshold of the exact joint-success exponent. A deterministic handoff near the intersection of the evidence and state constraints attains capacity asymptotically.

\paragraph{Contributions.}
More broadly, our framework characterizes fundamental limits on information transfer when decision information and continuation state compete for a shared communication budget.
\begin{enumerate}[leftmargin=*,nosep]
\item \textbf{Finite converse and handoff window.} Every causal checkpoint policy with almost-sure state recovery, including adaptive, randomized, and branch--source-dependent ones, obeys a two-constraint converse. Under linear fiber decay it confines the mean handoff time to an explicit window whose ends are set by the evidence and by the state.
\item \textbf{Exact capacity and success exponent.} For sources independent of the branch, with matched covers and capacity-achieving evidence, the robust capacity is $\capC/(\capC+h)$. For no-feedback DMC evidence, a one-shot Kraft--channel bound gives the joint-success capacity and the exact joint-success exponent above it. A checkpoint at a fixed time attains both, and a hard payload budget preserves them.
\item \textbf{Three sources of state cost.} Lossless accumulation of task records, lossy Hamming recovery, and unstable continuous dynamics meet the source-fiber conditions, each with its own rate $h$ (\cref{tab:instances}), and therefore share the same capacity and exponent formulas.
\end{enumerate}
Simulations with all three mechanisms respect these bounds at finite budgets and approach the capacity and the exponent as the budget grows (Section~\ref{sec:experiments}).

\section{Related Work}
\label{sec:related}
\paragraph{Agent context and reasoning interfaces.} 
Long-running agent handoffs require a compact context that lets a successor continue the task~\citep{kc-budathoki-2026-handoff}. Beyond guiding subsequent actions, retained execution records provide the evidence needed to verify what has already been accomplished~\citep{wang2026executionsdifferentgapsjudgment}. Reasoning and adaptive tool use~\citep{yao2023react,wu2026toolaugmentedpolicyoptimizationsynergizing}, reflective memory and experience management \citep{shinn2023reflexion,park2023generative,hao-etal-2026-recreate,liu2026sedm}, context compression and memory optimization \citep{jiang2023llmlingua,chevalier2023autocompressors,rae2019compressive,packer2023memgpt,liu2026metacognitivememorypolicyoptimization,liu-etal-2026-rcr,luo2026screenshottextmemorygui}, and multi-agent orchestration \citep{du2024debate,hong2024metagpt,chen2023frugalgpt,hao2026evolveteamcollaborativeselfevolution} provide practical examples of this interface.

\paragraph{Reasoning traces and latent interfaces.}
Long context windows do not remove this budget, because models use distant context unevenly \citep{liu2024lost,hsieh2024ruler} and streaming models keep a bounded cache \citep{xiao2024streaming}. The same boundary appears inside one model, where explicit reasoning traces carry intermediate state as text \citep{wei2022chain,nye2021scratchpads,wang2023selfconsistency,lightman2024verify} and latent computation must eventually be written out as tokens \citep{hao2025coconut,goyal2024pause}. Continuous CoT can maintain several reasoning traces in superposition \citep{gozeten2026continuous,zhu2026superposition}; hybrid systems use output-derived signals to alternate latent and explicit computation \citep{shi2026swi,li2026later}, and formal work analyzes latent-versus-explicit memory and discretization effects \citep{zou2026limits,zhang2026memory}. These works motivate fixed handoff interfaces; our model quantifies the shared budget for a decision and continuation state.

\paragraph{Sequential inference and channel reliability.} Correct-decoding exponents above DMC capacity originate with the Arimoto converse and the exact Dueck--K\"orner exponent \citep{arimoto1973,dueck1979}; variable-length feedback coding studies channels whose encoder receives feedback \citep{burnashev1976}. Sequential testing and stopping provide a second line of work on when to act on accumulated evidence \citep{wald1945sequential,chernoff1959sequential,shiryaev2008optimal}. Under resource constraints, the expected benefit of
acquiring additional evidence must also be weighed against its cost~\citep{zhu2026tokenbudgetedescalationfinancialdocument}. Our encoder receives no DMC feedback or branch oracle. Its stopping may depend on the outputs, and a single checkpoint must also carry the continuation state.

\paragraph{Information-theoretic state recovery.} Indirect rate distortion and joint communication--state-estimation address noisy reconstruction or channel state \citep{witsenhausen1980,kostina2013,sutivong2005}. Estimation entropy prices tracking in expanding dynamics \citep{liberzon2018entropy}, while event-triggered control shows that timing can carry state information \citep{khojasteh2020timing}; communication--sensing work also studies message/state tradeoffs \citep{chang2022rate}. Our source-fiber counting yields a Kraft-type constraint on the payload, which average information bounds do not give. Under matched covers and DMC evidence it yields a product construction and an exact success exponent for every source with linear fiber decay, while the general converse also covers nonlinear dynamics and branch--source dependence.

\section{Problem Setup}
\label{sec:setup}

\subsection{Handoffs and Semantic Checkpoints}
\label{sec:handoff-model}
A sender acquires evidence about an unknown task branch while the state that a successor needs keeps growing. It chooses when to stop and what to transmit, and the receiver must recover the branch and a valid continuation state from the message alone. All logarithms are natural, so information is measured in nats.

Let the branch $\Theta$ be uniform on $[M]$, and let the complete task source $\Omega$, which may depend on the branch, take values in a standard Borel space. The source information available by time $t$ is a sigma-field $\mathcal A_t\subseteq\sigma(\Omega)$ that increases with $t$. The task state $G_t(\Omega)$ takes values in a standard Borel space and is $\mathcal A_t$-measurable, and a measurable success relation $\sim_t$ specifies which reconstructions are valid continuation states.

The sender observes evidence $X_1,X_2,\ldots$ but not the branch, and may randomize with a private seed $R_{\rm pol}$ independent of $(\Theta,\Omega,X^\infty)$. Its information at time $t$ is $\mathcal F_t:=\sigma(R_{\rm pol},X^t)\vee\mathcal A_t$. In the device-triage example, $\Theta$ is the underlying fault class, $X_t$ is the diagnostic observation available at time $t$, $\Omega$ collects the continuation records, $\mathcal A_t$ is the source information available by time $t$, and a valid continuation state preserves the information needed for subsequent diagnosis.

\begin{definition}[Semantic checkpoint]
\label[definition]{def:checkpoint}
A \emph{checkpoint policy} consists of an almost-surely finite stopping time $\tau$ for $(\mathcal F_t)$ with $H(\tau)<\infty$, a payload $U\in[V]$ measurable with respect to $\mathcal F_\tau$, and receiver maps $\widehat\Theta$ and $\widehat G$ applied to the handoff message $Y=(\tau,U)$, which we call a \emph{semantic checkpoint}. Its \emph{budget} is the Shannon description length
\begin{equation}
B:=\log V+H(\tau).
\label{eq:budget}
\end{equation}
\end{definition}

The receiver sees the handoff time, so the budget charges it. The events of state recovery and of joint success are \[ \mathcal S:=\{\widehat G(Y)\sim_\tau G_\tau(\Omega)\},\qquad\mathcal E:=\{\widehat\Theta(Y)=\Theta\}\cap\mathcal S. \] For a language-agent interface that allows strings of at most $L$ tokens from a vocabulary of size $K_{\rm tok}$, counting these strings gives $\log V\leq L\log K_{\rm tok}+O(1)$. A hard token limit thus caps the payload budget; it does not identify token count with useful task information.

For the converse, the only assumption on the evidence is that it reveals the branch at a bounded rate.

\begin{assumption}[Evidence rate]
\label{ass:evidence}\label{ass:stopped-evidence}
For every $s\geq1$ and $P_{X^{s-1},\Omega}$-almost every history $(x^{s-1},\omega)$, \[ I(\Theta;X_s\mid X^{s-1}=x^{s-1},\Omega=\omega)\leq\capC. \]
\end{assumption}

Each observation reveals at most $\capC$ nats about the branch, whatever has been seen so far. A no-feedback discrete memoryless channel (DMC) of capacity $\capC$ satisfies this at every history, because each output depends on the branch only through its input \citep{cover2006}. The bound must hold at every history because an adaptive policy chooses which histories occur. Replacing $X_s$ by a dummy symbol for $s>\tau$ gives a process $\bar X$ that determines $Y$ together with $\Omega$ and the policy seed $R_{\rm pol}$. Given $(\Omega,R_{\rm pol},\bar X^{s-1})$, its $s$-th coordinate reveals on average at most $\capC\,\Pp(\tau\geq s)$ nats about the branch. \cref{lem:stopped} is stated in Appendix~\ref{app:core-information-lemmas} and proved in Appendix~\ref{app:proof-stopped}, both in the supplementary material. Summing over $s$ gives, for every checkpoint policy with $\E\tau<\infty$, \[ I(\Theta;Y\mid\Omega)\leq I(\Theta;\bar X\mid\Omega,R_{\rm pol})\leq\capC\E\tau. \]

\subsection{Source Fibers and Capacities}
\label{sec:fiber-capacity}

\begin{definition}[Source fiber]
\label[definition]{def:fiber}
For a time $t$ and a candidate reconstruction $w$, the \emph{source fiber} $S_t(w):=\{\omega:w\sim_tG_t(\omega)\}$ is the set of source realizations for which $w$ is a valid continuation state. The \emph{state cost} at time $t$ is the negative logarithm of the largest fiber mass, \[ \Lambda_t:=-\log q_t,\qquad q_t:=\sup_wP_\Omega(S_t(w)), \] and the conditional state cost $\Lambda_{\theta,t}$ is defined in the same way with $P_{\Omega\mid\Theta=\theta}$ in place of $P_\Omega$.
\end{definition}

A reconstruction that is valid almost surely confines the source to one fiber, so carrying the state at time $t$ costs at least $\Lambda_t$ nats, and an almost-sure cover needs at least $e^{\Lambda_t}$ labels. For records that must be kept exactly, each fiber is a single record history and $\Lambda_t$ is the log-number of equally likely histories.

\begin{assumption}[Source-fiber decay]
\label{ass:fiber-growth}
There are constants $c\geq0$ and $h>0$ such that $\Lambda_t\geq c+ht$ for every $t\geq0$.
\end{assumption}

The largest set of sources that one reconstruction serves has mass at most $e^{-c-ht}$ at time $t$, so $h$ is the exponential rate at which the state becomes costly to carry. The assumption concerns the source and the success relation, not the policy; Section~\ref{sec:instances} verifies it for three mechanisms of state growth.

\begin{definition}[Handoff capacities]
\label[definition]{def:capacity}
Fix the source law, task state, and success relation, and consider sequences of admissible evidence processes, those satisfying \cref{ass:evidence}, and checkpoint policies with budgets $B_n\to\infty$ and branch loads $\liminf_n(\log M_n)/B_n\geq\beta$. The \emph{robust capacity} $\beta^*_{\rm robust}$ is the supremum of the loads attainable with $\Pp(\mathcal S_n)=1$ and $\Pp(\widehat\Theta_n\neq\Theta_n)\to0$. The \emph{joint-success capacity} $\beta^*_{\rm joint}$ is the supremum attainable with $\Pp(\mathcal E_n)\to1$.
\end{definition}

The converses below hold for every evidence process that satisfies \cref{ass:evidence}; attainment uses the most informative admissible one.

\section{Main Results}
\label{sec:results}
Section~\ref{sec:converse-general} bounds every checkpoint policy under \cref{ass:evidence} and adds \cref{ass:fiber-growth} for the handoff window. Section~\ref{sec:robust-capacity} adds independence of branch and source and matched covers to obtain the robust capacity, and Sections~\ref{sec:kraft} and~\ref{sec:exponent} assume DMC evidence to obtain the Kraft--channel bound and the exact exponent.

\subsection{Finite-Budget Converse and Handoff Window}
\label{sec:converse-general}
For $M\geq2$ and $0\leq\delta\leq1-1/M$, the Fano requirement \[ F_\delta(M):=\log M-h_2(\delta)-\delta\log(M-1), \] where $h_2$ is the binary entropy function, is the information about the branch that a decoder with branch error $\delta$ must extract by Fano's inequality \citep{fano1961transmission,cover2006}; set $F_\delta(1):=0$.

\begin{theorem}[Finite-budget converse]
\label{thm:source-converse}
Under \cref{ass:evidence}, let a checkpoint policy have $\E\tau<\infty$, almost-sure state recovery, and branch error at most $\delta\leq1-1/M$. Let $\overlap:=I(\Theta;\Omega)$. Then
\begin{align}
F_\delta(M)-\overlap&\leq\capC\E\tau,\label{eq:source-evidence-bound}\\
B&\geq F_\delta(M)-\overlap+\E \Lambda_\tau,\label{eq:source-budget-marginal}\\
B&\geq F_\delta(M)+\E \Lambda_{\Theta,\tau}.\label{eq:source-budget-conditional}
\end{align}
\end{theorem}

\begin{proof}
Fano's inequality and \cref{lem:stopped} (see Appendix~\ref{app:core-information-lemmas} in the supplementary material) give \[ F_\delta(M)\leq I(\Theta;Y)\leq\overlap+I(\Theta;Y\mid\Omega)\leq\overlap+\capC\E\tau. \] For each message $y=(t,u)$ of positive probability, almost-sure recovery puts $P_{\Omega\mid Y=y}$ inside the fiber $S_t(\widehat G(y))$, so the small-set bound in the proof of \cref{lem:small-set-information} (see Appendix~\ref{app:proof-state}) gives $D(P_{\Omega\mid Y=y}\|P_\Omega)\geq \Lambda_t$; conditioning also on $\Theta=\theta$ gives $\Lambda_{\theta,t}$. Averaging yields $I(\Omega;Y)\geq\E \Lambda_\tau$ and $I(\Omega;Y\mid\Theta)\geq\E \Lambda_{\Theta,\tau}$. The two chain-rule expansions of $I(\Theta,\Omega;Y)\leq H(Y)\leq B$ then give the budget inequalities.
\end{proof}

The marginal bound charges the shared information $\overlap$ once, while the conditional bound measures fibers under the branch-conditioned source law; for an independent source both reduce to $F_\delta(M)+\E \Lambda_\tau\leq B$. If state recovery may fail with probability $\rho$, the state term in \eqref{eq:source-budget-marginal} weakens to $\E[\ind_{\mathcal S}\Lambda_\tau]-h_2(\rho)$ (see Appendix~\ref{app:recovery-failure} in the supplementary material); the results of Sections~\ref{sec:kraft} and~\ref{sec:exponent} allow such failures.

\begin{corollary}[Handoff window]
\label[corollary]{cor:linear}
Under \cref{ass:evidence,ass:fiber-growth}, every checkpoint policy as in \cref{thm:source-converse} satisfies
\begin{equation}
F_\delta(M)\leq\overlap+\frac{\capC}{\capC+h}(B-c).
\label{eq:linear-load}
\end{equation}
If moreover $\capC>0$ and the branch information $A_\delta(M):=[F_\delta(M)-\overlap]_+$ that the evidence must supply is positive, its mean handoff time satisfies
\begin{equation}
\frac{A_\delta(M)}{\capC}\leq\E\tau\leq\frac{B-c-A_\delta(M)}{h},
\label{eq:mean-window}
\end{equation}
and this interval is nonempty exactly when \eqref{eq:linear-load} holds.
\end{corollary}

\begin{figure}[t]
\centering \includegraphics[width=\linewidth]{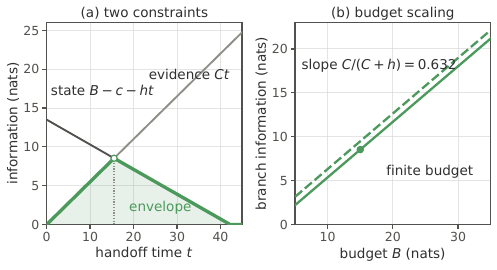}
\caption{The constraints of \cref{cor:linear} at $\capC=0.55$, $h=0.32$, $c=1.5$, and $B=15$. (a) Evidence $\capC t$ and state allowance $B-c-ht$ cross at $t^*=15.52$; the shaded envelope is their minimum. (b) The offset $c$ shifts the finite-budget bound (solid) but not its slope $\capC/(\capC+h)$ (dashed).}
\label{fig:capacity}
\end{figure}

The window states the tradeoff at a finite budget. Its left end comes from the evidence constraint, since an earlier mean handoff time cannot supply $A_\delta(M)$ nats about the branch, and its right end comes from the state constraint, since a later one leaves too little budget for the state. Raising the target $A_\delta(M)$ shrinks the window from both sides, raising $B$ or lowering $c$ widens it, and adaptive timing cannot escape it because both constraints bind the mean $\E\tau$ (see Appendix~\ref{app:proof-envelope} in the supplementary material). At the largest $F_\delta(M)$ that \eqref{eq:linear-load} allows, the window shrinks to the single time $t^*:=(B-c)/(\capC+h)$, at which the evidence $\capC t$ meets the state allowance $B-c-ht$. Since $F_\delta(M)\geq(1-\delta)\log M-\log2$, \eqref{eq:linear-load} also forces the branch error floor
\begin{equation}
\delta\geq1-\frac{\overlap+\capC(B-c)/(\capC+h)+\log2}{\log M}.
\label{eq:semantic-floor}
\end{equation}
\Cref{fig:capacity} draws the two constraints at reference parameters. Appendix~\ref{app:reference-window} in the supplementary material tabulates the window and its sensitivity; Appendix~\ref{app:integer-intersections} gives the integer-time comparison.

\begin{example}[Edge-to-cloud diagnostic handoff]
\label{ex:debugging}
In a stylized version of the device-triage example, suppose continuation records are i.i.d.\ uniform on $[K]$ and independent of the fault class. The state must preserve every record so the successor can query any of them. Each fiber is then a single record history, and \cref{ass:fiber-growth} holds with $c=0$ and $h=\log K$. If each step also reveals at most $\capC$ nats about the fault class, \cref{cor:linear} allows at most $\capC B/(\capC+h)$ nats of diagnosis in a handoff of $B$ nats, however the sender times it, and its window forces the mean handoff time toward $t^*$ as this limit is approached. With one bit of evidence and $K=16$ per step, at most a fifth of the budget can identify the fault class.
\end{example}

\subsection{Robust Capacity}
\label{sec:robust-capacity}
\Cref{ass:fiber-growth} lower-bounds the cost of carrying the state. Attaining the capacity also needs a causal index that carries the state at this cost to first order.

\begin{assumption}[Matched covers]
\label{ass:matched-covers}
For every $t$ there are an $\mathcal A_t$-measurable index $Q_t(\Omega)\in[N_t]$ and a decoder $\gamma_t$ such that $\gamma_t(Q_t(\Omega))\sim_tG_t(\Omega)$ almost surely and $\log N_t\leq c+ht+o(t)$.
\end{assumption}

The uniform sources of Section~\ref{sec:instances} satisfy both assumptions. For skewed records the fiber rate of \cref{ass:fiber-growth} and the cover rate of \cref{ass:matched-covers} separate. Fibers shrink at the min-entropy rate, whereas an almost-sure cover must index every possible prefix, so covers do not attain the converse below.

\begin{theorem}[Robust capacity]
\label{thm:fiber-capacity}
Under \cref{ass:evidence,ass:fiber-growth}, suppose $\Theta\perp\Omega$. Every checkpoint policy with $M\geq2$, branch error at most $\delta\leq1-1/M$, and almost-sure state recovery satisfies \[ F_\delta(M)\leq\capC\E\tau, \qquad F_\delta(M)+c+h\E\tau\leq B, \] so $\beta^*_{\rm robust}\leq\capC/(\capC+h)$. If \cref{ass:matched-covers} also holds and the evidence family contains reliable codes at every rate below $\capC$, then $\beta^*_{\rm robust}=\capC/(\capC+h)$.
\end{theorem}

\begin{proof}
The proof of \eqref{eq:source-budget-conditional} does not use $\E\tau<\infty$; with independence and \cref{ass:fiber-growth} it gives $F_\delta(M)+c+h\E\tau\leq B$, so $\E\tau<\infty$. With $\overlap=0$, \cref{thm:source-converse,ass:fiber-growth} then give the two inequalities. Eliminating $\E\tau$ gives $F_\delta(M)\leq\capC(B-c)/(\capC+h)$, and dividing by $B$ with $\delta\to0$ and $B\to\infty$ bounds the capacity. For attainment, stop at a fixed time $t$, pair a reliable code of rate $r<\capC$ with the causal cover index, and send both in one payload with $e^{rt+c+ht+o(t)}$ symbols. The budget is $(r+h)t+o(t)$, state recovery is certain, and branch error vanishes; letting $r\uparrow\capC$ gives $\capC/(\capC+h)$ (see Appendices~\ref{app:dmc-lemma} and~\ref{app:product} in the supplementary material). When $\capC=0$, a single branch attains the zero rate.
\end{proof}

\subsection{Kraft--Channel Bound}
\label{sec:kraft}
To count how many branch labels the evidence can separate, we now fix a channel.

\begin{assumption}[DMC evidence]
\label{ass:matched-dmc}
$\Theta\perp\Omega$, and the evidence is a branch-indexed codebook over a fixed finite no-feedback DMC $W$ with capacity $\capC$: each branch $\theta$ has an infinite input codeword $f(\theta)=(f_s(\theta))_{s\geq1}$, and \[\textstyle\Pp(X^t=x^t\mid\Theta=\theta,\Omega=\omega)=\prod\limits_{s=1}^tW(x_s\mid f_s(\theta)). \] The codebook may vary with the problem size.
\end{assumption}

The sender sees only channel outputs, never the branch. \Cref{ass:matched-dmc} implies \cref{ass:evidence} and, by the coding theorem, supplies reliable codes at every rate below $\capC$. The capacities and the exponent below optimize over the codebook as well as the policy, whereas the converses of Section~\ref{sec:converse-general} hold for every evidence process of rate $\capC$.

\Cref{thm:source-converse} charges information on average. The exponent needs instead a Kraft--McMillan-type count, at each time, of the branch labels a payload can serve and of how many of them the channel can separate \citep{kraft1949,mcmillan1956}. Let $P_{\rm c}^\star(\ell,t)$ be the largest average correct-decoding probability of an $\ell$-message, $t$-use code over $W$ under a uniform prior, and let $\overline g_t$ be the least concave majorant on $[0,M]$ of \[ g_t(\ell):=\ell P_{\rm c}^\star(\ell,t)\quad(1\leq\ell\leq M),\qquad g_t(0):=0. \] A payload of $V$ symbols pairs on average at most $Vq_t$ branch labels with the realized source, and the channel resolves $\ell$ labels with total correct mass at most $\overline g_t(\ell)$.

\begin{theorem}[Kraft--channel bound]
\label{thm:checkpoint-kraft}
Under \cref{ass:fiber-growth,ass:matched-dmc}, every checkpoint policy with payload alphabet $[V]$ satisfies, for each $t\geq0$, \[ \Pp(\mathcal E,\tau=t)\leq\min\Bigl\{P_{\rm c}^\star(M,t),\ \tfrac1M\overline g_t\bigl(\min\{M,Vq_t\}\bigr)\Bigr\}. \]
\end{theorem}

\emph{Proof sketch.} Let $S_{t,u}$ be the fiber of the reconstruction that payload $u$ carries at time $t$, and let $L_t(\omega)$ count the distinct labels $\widehat\Theta(t,u)$ with $\omega\in S_{t,u}$. Joint success at $\tau=t$ needs the branch among these labels, and given $\Omega=\omega$ the channel resolves them with total correct mass at most $g_t(L_t(\omega))$. Since $\E L_t(\Omega)\leq\sum_uP_\Omega(S_{t,u})\leq Vq_t$, concavity and monotonicity of $\overline g_t$ give \[\textstyle \Pp(\mathcal E,\tau=t)\leq\frac1M\E\,g_t\bigl(L_t(\Omega)\bigr)\leq\frac1M\overline g_t\bigl(\min\{M,Vq_t\}\bigr); \] the first arm is the plain channel bound (see Appendix~\ref{app:proof-checkpoint-kraft} in the supplementary material).\qed

The bound covers adaptive and randomized policies and policies that may fail to recover the state. Summing $\overline g_t(x)\leq x$ over $t$ gives the fixed-alphabet ceiling
\begin{equation}
\textstyle\Pp(\mathcal E)\leq\frac{Ve^{-c}}{M(1-e^{-h})},
\label{cor:fixed-v}
\end{equation}
which needs only $\Theta\perp\Omega$ and \cref{ass:fiber-growth}, since independence then bounds the probability of success at $\tau=t$ by $Vq_t/M$. Joint success probability at least $1-\delta'$ therefore forces $\log M\leq\log V-c-\log(1-e^{-h})-\log(1-\delta')$.

\subsection{Exact Success Exponent}
\label{sec:exponent}
Above capacity the joint success must vanish, and its exponent combines the decoding exponent of the channel with the state cost. The Arimoto--Dueck--K\"orner theorem \citep{arimoto1973,dueck1979} gives the optimal correct-decoding exponent of $W$, \[ E_{\rm sc}(r):=\lim_{t\to\infty}-\tfrac1t\log P_{\rm c}^\star(\lceil e^{rt}\rceil,t), \] which is zero exactly for $r\leq\capC$ and never exceeds $r$. With $M=e^{\beta B}$ branches, consider a checkpoint at time $sB$ whose payload names $e^{kB}$ of them, the protected branches. The true branch is among them with probability $e^{-(\beta-k)B}$, decoding them from $sB$ observations costs the exponent $\Psi(s,k):=sE_{\rm sc}(k/s)$, with $\Psi(0,k):=k$, and the state fits in the payload only if $k+hs\leq1$. The exponent optimizes over these choices, \[ E_{\rm sf}(\beta):=\inf_{\substack{0\leq s\leq1/h\\0\leq k\leq\min\{\beta,1-hs\}}}\{\beta-k+\Psi(s,k)\}. \] For $B>0$ and $\beta\geq0$, let $P_{\rm joint}^\star(B,\beta)$ be the supremum of the joint success probability over DMC codebooks and checkpoint policies with budget at most $B$ and $M=\lceil e^{\beta B}\rceil$; the policies may fail to recover the state.

\begin{theorem}[Exact success exponent]
\label{thm:checkpoint-exponent}
Under \cref{ass:fiber-growth,ass:matched-covers,ass:matched-dmc}, \[ \lim_{B\to\infty}-\tfrac1B\log P_{\rm joint}^\star(B,\beta)=E_{\rm sf}(\beta), \] and a checkpoint at a deterministic time attains the limit. Moreover, $E_{\rm sf}(\beta)=0$ exactly when $\beta\leq\capC/(\capC+h)$.
\end{theorem}

\emph{Proof sketch.} Let $\overline P_t$ be the bound of \cref{thm:checkpoint-kraft} with $V=e^B$, and let $T_B:=\lceil(B-c)/h\rceil$. Since $\overline P_t\leq Vq_t/M\leq e^{B-c-ht}/M$, every policy satisfies \[\textstyle \Pp(\mathcal E)\leq\sum_t\overline P_t\leq T_B\max_{t<T_B}\overline P_t+\frac{e^{-\beta B}}{1-e^{-h}}. \] The last term is the value at $(s,k)=(0,0)$, and the number of earlier terms grows only linearly with the budget, so in the exponent adaptive timing gains nothing over the best single time. At $t\approx sB$ the payload pairs on average at most $e^{B\min\{\beta,1-hs\}}$ labels with the source, and if it pairs $e^{kB}$ of them, the channel decodes them with average probability at most $e^{-B\Psi(s,k)+o(B)}$. A two-point representation of $\overline g_t$ (see Appendix~\ref{app:proof-checkpoint-exponent} in the supplementary material) then gives, for some $k\leq\min\{\beta,1-hs\}$, \[ \overline P_t\leq e^{-B(\beta-k+\Psi(s,k)-o(1))}. \] For $k+hs<1$, a deterministic checkpoint at $t=\lfloor sB\rfloor$ with an optimal $e^{kB}$-message code and the matched cover index attains this value.\qed

A zero exponent does not by itself give joint success tending to one, so the joint-success capacity needs a separate argument.

\begin{corollary}[Joint-success capacity]
\label[corollary]{cor:joint-capacity}\label[corollary]{cor:payload-exponent}
Under \cref{ass:fiber-growth,ass:matched-covers,ass:matched-dmc}, $\beta^*_{\rm joint}=\capC/(\capC+h)$. The same capacity and the exponent $E_{\rm sf}(\beta)$ hold when the receiver sees the handoff time at no charge and only $\log V\leq b$ is imposed, with $M_b=\lceil e^{\beta b}\rceil$ and the capacity defined as the supremum of loads $\liminf_b(\log M_b)/b$ attainable with $\Pp(\mathcal E)\to1$.
\end{corollary}

\emph{Proof sketch.} The hard payload comes first, because the converse for $\beta^*_{\rm joint}$ uses it. For the hard payload, the converse uses only $V\leq e^b$ and sums the per-time bounds of \cref{thm:checkpoint-kraft}, and a deterministic checkpoint attains the exponent. Below the threshold with $\capC>0$, choose $r<\capC$ and $s$ with $\beta/r<s<(1-\beta)/h$: a deterministic checkpoint then has payload rate at most $\beta+hs+o(1)<1$, recovers the state, and has vanishing branch error (see Appendix~\ref{app:proof-payload-exponent} in the supplementary material). For $\beta^*_{\rm joint}$, attainment is the construction of \cref{thm:fiber-capacity}. For the converse, a sequence above capacity with vanishing joint error keeps most branches reliable; restricting the codebook to those branches yields a hard-payload system that contradicts the positive exponent (see Appendix~\ref{app:proof-joint-capacity}).\qed

\section{Three Sources of State Cost}
\label{sec:instances}
The capacity and the exponent depend on the source only through $h$; the offset $c$ matters only at finite budgets. Three different mechanisms of state growth meet \cref{ass:fiber-growth,ass:matched-covers}.

\begin{proposition}[Three instances]
\label[proposition]{cor:fiber-instances}\label[proposition]{cor:hamming-stream}\label[proposition]{thm:capacity}
Each source in \cref{tab:instances} is independent of $\Theta$ and of the evidence and satisfies \cref{ass:fiber-growth,ass:matched-covers} with the listed $(c,h)$. Under \cref{ass:matched-dmc}, each therefore has
\begin{equation}
\beta^*_{\rm robust}=\beta^*_{\rm joint}=\frac{\capC}{\capC+h}
\label{eq:branchcapacity}
\end{equation}
and joint-success exponent $E_{\rm sf}(\beta)$ at its rate $h$.
\end{proposition}

\begin{table}[t]
\centering \footnotesize
\begin{tabular}{@{}llcc@{}}
\toprule
Mechanism & Valid reconstruction & $c$ & $h$\\
\midrule
(i) Lossless records & $\widehat J^t=J^t$ & $\log N_0$ & $\log K$\\
(ii) Lossy records & $d_H(\widehat J^t,J^t)\leq\lfloor Dt\rfloor$ & $0$ & $h_D$\\
(iii) Unstable state & $\|\widehat Z-Z_t\|_\infty\leq\epsilon$ & $c_\epsilon$ & $d\log a$\\
\bottomrule
\end{tabular}
\caption{Three sources of state cost. In (i) and (ii), $J_1,J_2,\ldots$ are i.i.d.\ $\mathrm U[K]$. The history $J^t$ lists all records through time $t$, including an independent $J_0\sim\mathrm U[N_0]$ in (i). In both cases $\mathcal A_t=\sigma(J^t)$. In (iii), $Z_0\sim\mathrm U[-R,R]^d$ and $Z_t=a^tZ_0$. Here $K\geq2$, $0\leq D<1-1/K$, $h_D:=F_D(K)$, the rate--distortion function of a uniform $K$-ary source, $a>1$, $\epsilon\in(0,R]$, and $c_\epsilon:=d\log(R/\epsilon)$.}
\label{tab:instances}
\end{table}

\paragraph{Records.} Case (i) captures a stylized version of the device-triage setting: each new sensor reading or diagnostic log is a one-off record that the cloud agent cannot fetch again. The edge agent must choose when to hand off because waiting provides more evidence about the fault class while adding records that consume the same finite message budget. A record stands for what remains after the sender has compressed away redundancy, so for uniform records $h=\log K$ is the number of nats of new task-relevant information per step. Suppose that, given the full record history and the checkpoint, every record has a positive probability of being queried after handoff. Then answering the query correctly with probability one is equivalent to recovering all records almost surely. Case (ii) relaxes exact recovery to a Hamming budget, and random covering codes \citep{shannon1959fidelity} attain the smaller rate $h_D$ causally (see Appendix~\ref{app:proof-hamming-stream} in the supplementary material). For $D=0$ it reduces to case (i); for $D\geq1-1/K$ the fibers no longer shrink exponentially. Shared storage or tool replay would act as side information at the receiver and lies outside this model.

\paragraph{Continuous state.} Case (iii) adds no new randomness. It expands a fixed initial state, so a fixed absolute tolerance requires ever finer localization, as for unstable systems under rate limits \citep{liberzon2018entropy}. For a general measurable state map, a global small-preimage condition with log-volume profile $\chiF(t)$ gives $\Lambda_t\geq c_\epsilon+\chiF(t)$, so the converse holds with $ht$ replaced by $\chiF(t)$. For a convex, nondecreasing profile with $\chiF(0)=0$, $A_\delta(M)\leq\sup_{t\geq0}\min\{\capC t,B-c_\epsilon-\chiF(t)\}$ (see Appendix~\ref{app:continuous} and its proof in Appendix~\ref{app:proof-cont-envelope}, both in the supplementary material). This condition is global, and local Lyapunov growth alone does not imply it (see Appendix~\ref{app:geometry}).

\section{Simulations}
\label{sec:experiments}

\begin{figure}[t]
\centering \includegraphics[width=\columnwidth]{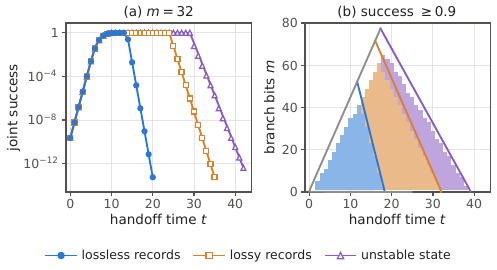}
\caption{Joint success at $B=128$ bits. (a) $m=32$: measurements (markers) and the bound $\overline P_t$ (lines). (b) Times with joint success at least 0.9 (shaded) and the window of \cref{cor:linear} for $\delta=0.1$ (lines).}
\label{fig:handoff-window}
\end{figure}

The converses hold at every budget, but the capacity and the exponent are attained only as the budget grows. We test deterministic checkpoints at budgets from 64 to 1024 bits for the three mechanisms in \cref{tab:instances}. We compute the channel capacity $\capC$, the state rate $h$, and the erasure-counting bound \eqref{eq:sim-bound} specified in Appendix~\ref{app:simulation-bound}. Joint success stays below this bound up to sampling error, with a gap of less than one bit in \cref{fig:handoff-window}a. In \cref{fig:handoff-window}b, whenever our scheme reaches joint success of at least 0.9, $t_m$ is the last handoff time meeting that target. The largest load carried with joint success 1/2 approaches $\capC/(\capC+h)$ from below, and above this load the measured exponent approaches $E_{\rm sf}(\beta)$ of \cref{thm:checkpoint-exponent}.

\paragraph{Setup.}
The branch is a vector of $m$ bits, so $M=2^m$. Each use of the evidence channel reveals the parity of a fixed random subset of these bits through a binary erasure channel with erasure probability 1/2; this random linear code is a branch-indexed codebook as in \cref{ass:matched-dmc}. A time step has eight uses, so $\capC=4$ bits per step. In this section budgets, rates, and state costs are in bits, while $\beta^*=\capC/(\capC+h)$ and the exponents are unit-free. Each step adds a record or advances the dynamics: (i) seven-bit records kept exactly, with $(c,h)=(0,7)$; (ii) a per-record variant of case (ii), the same records with at most one bit error each, whose exact cover is the perfect Hamming (7,4) code, with $(c,h)=(0,4)$; and (iii) $Z_t=3^tZ_0$ with $d=2$ and $\epsilon=R/4$, so that $(c,h)=(4,\log_29)$. Hence $\beta^*=0.36$, 0.50, and 0.56.

A checkpoint at a deterministic time $t$ has $H(\tau)=0$. When the state cover fits, the $B$-bit payload carries its index and $\min\{m,\lfloor B-c-ht\rfloor\}$ branch bits. Otherwise, it covers only a fraction of the sources and the receiver guesses the branch. If some branch bits do not fit, the sender decides among the branches whose unsent bits are zero, as in the label counting behind \cref{thm:checkpoint-kraft}. We write $t_m:=\lfloor(B-c-m)/h\rfloor$ for the last time at which the state and all branch bits fit, and $\overline P_t$ for the bound \eqref{eq:sim-bound} from Appendix~\ref{app:simulation-bound}, a relaxation of \cref{thm:checkpoint-kraft} based on the number of unerased bits. Each estimate averages the exact success probability given the code and the erasures, with importance sampling when this probability is small; Appendix~\ref{app:simulation-estimator} checks the estimator against an exact computation and against the actual decoder.

\subsection{Joint Success and the Handoff Window}
\label{sec:sim-window}

\Cref{fig:handoff-window}a follows 32 branch bits through time at a budget of 128 bits. Joint success grows geometrically while the erasures limit the informative uses, exceeds 0.9 from time 10 to $t_m$, and stays inside the window of \cref{cor:linear} for $\delta=0.1$. Each step after $t_m$ adds $h$ bits of state and removes about as many branch bits from the payload, so joint success then falls by about the factor $2^{-h}$ per step. The gap of less than one bit to the bound comes from the rank loss of the random code and, for the unstable source, from rounding its payload split.

\Cref{fig:handoff-window}b repeats this for every even $m$. For each source, the times with joint success at least 0.9 lie inside the window, and the last of them is always $t_m$. The first lies 1.2 to 4.2 steps after the evidence edge $A_\delta(M)/\capC$, a gap that combines the slack of Fano's inequality at $\delta=0.1$ with the finite-length cost of the code. As the number of branch bits grows, the window shrinks from both sides, and the times with joint success at least 0.9 disappear before it reaches the capacity point $\beta^*(B-c)$.

\begin{figure}[t]
\centering \includegraphics[width=\columnwidth]{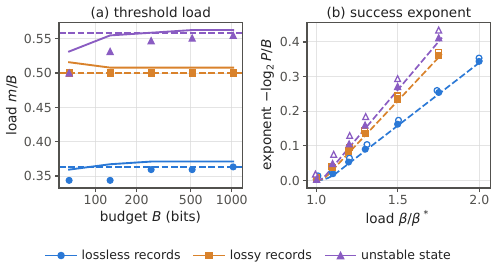}
\caption{Scaling with the budget. (a) Largest load with joint success at least 1/2 (markers), converse threshold (solid), and $\beta^*$ (dashed). (b) Measured exponents at $B=128$ (open) and 512 (filled), and $E_{\rm sf}(\beta)$ (dashed).}
\label{fig:handoff-capacity}
\end{figure}

\subsection{Scaling with the Budget}
\label{sec:sim-scaling}

\Cref{fig:handoff-capacity}a reports the largest tested load $m/B$ at which our scheme achieved joint success of at least 1/2 for each budget. We selected the time that maximizes $\overline P_t$ for each load. At each reported threshold, the selected time is $t_m$. For every source and budget, the load stays below the converse threshold, the largest load with $\sum_t\overline P_t\geq1/2$, which also bounds adaptive policies. The load never exceeds $\beta^*$ and is within 0.004 of it at the largest budget. For budgets of at least 128 bits, the converse threshold lies at most 0.008 above $\beta^*$; the sum over times, which covering adaptive policies requires, accounts for this excess.

Above capacity, joint success vanishes at the rate that \cref{thm:checkpoint-exponent} predicts (\cref{fig:handoff-capacity}b). At 512 bits the measured exponent exceeds $E_{\rm sf}(\beta)$ by at most 0.011 for every source and load, and for every load except those at capacity the excess shrinks by roughly a third to a half each time the budget doubles. At this budget, the time that maximizes $\overline P_t$ is the same for all loads from about $1.2\beta^*$ to $2\beta^*$ and lies within 0.3 steps of the minimizer of $E_{\rm sf}$. Above capacity the checkpoint thus protects as many branch bits as the state leaves room for and guesses the remaining ones.

\section{Discussion}
\label{sec:discussion}

\paragraph{Conclusion.} A semantic checkpoint must carry decision information and continuation state in one budget. Every causal checkpoint policy that recovers the state almost surely obeys a finite-budget converse with an explicit handoff window, and for sources independent of the decision with matched covers, the robust capacity is $\capC/(\capC+h)$. For DMC evidence, a fixed-time checkpoint attains the joint-success capacity and the exact exponent above it. Lossless records, lossy records, and unstable dynamics share this law with different rates $h$, and in simulations of all three the load and the exponent approach their limits as the budget grows. To first order, a handoff depends on two rates, the information $\capC$ that a step reveals about the decision and the growth rate $h$ of the state.

\paragraph{Limitations.} The capacities assume exponentially shrinking fibers, a source independent of the decision, matched covers, and evidence that achieves $\capC$, and the exponent also assumes no-feedback DMC evidence. Adaptively chosen tests, interactive handoffs in which the successor can ask questions, side information at the receiver, and dependent task streams remain open. The device-triage scenario in the Introduction is illustrative rather than an empirical case study; we do not evaluate the framework on real device or agent handoff traces. Estimating $\capC$ and $h$ on real agent traces would show how closely practical handoffs approach the bounds of \cref{cor:linear}.

\bibliography{references}

\clearpage
\appendix

\twocolumn[
\begin{center}
{\LARGE\bfseries Wait or Sync: The Exact Success Exponent and Capacity \\ of Semantic Checkpoints for Agent Handoffs \par}

\vspace{0.1in}

{\Large Supplementary Material \par}

\vspace{1em}
\end{center}
]

\section{Core Converse and Capacity Proofs}
\label{app:core-proofs}

\subsection{Proof Roadmap and Standing Conventions}
\label{app:roadmap}

\Cref{app:core-proofs} proves the finite converse and its continuous-state specialization, the handoff window, the Kraft--channel bound, the exact success exponent, the joint-success capacity, and the three instances of \cref{cor:fiber-instances}.  \Cref{app:main-support} summarizes the assumptions for each result and compares continuous and integer handoff times, and \cref{app:simulations} specifies the simulations.

The central proof has four layers.  First, we make the causal interface precise.  Exogenous seed randomization may change a stopping or encoding rule, but it cannot change the conditional law of the environment.  A padded observation process then turns a random horizon into an ordinary countable sequence, and each active coordinate costs at most $\capC$ nats.  Second, almost-sure state recovery confines the conditional law of the source to one fiber, and comparing that law with the source marginal by relative entropy prices the fiber's mass; for the continuous state the fiber is a small preimage, priced without finite differential entropies.  Third, Fano's inequality and an information-overlap identity combine the two resources, while conditional small-set probabilities give the scale-aware max refinement.  Fourth, range restriction over fibers and concavification produce the one-shot Kraft bound.  The DMC correct-decoding exponent, an integer-time Laplace argument, and a separately summed infinite tail then give the exact exponent; the product of a channel code and a state cover supplies achievability.

All random variables are defined on one probability space.  Their state spaces are assumed standard Borel; this covers every finite alphabet, Euclidean state space, countable stopping time, and infinite product alphabet used below.  Regular conditional probabilities and measurable versions of the encoders therefore exist.  Equalities between conditional kernels are always understood outside a null set for the conditioning law.  All logarithms and entropies use nats.  We write $X^s=(X_1,\ldots,X_s)$ and $X^0$ for the empty history.  Relative entropy is \[ D(P\|Q)=
\begin{cases}
\displaystyle\int \log\left(\frac{dP}{dQ}\right)dP,
   &P\ll Q,\\[3pt]
+\infty,&\text{otherwise},
\end{cases}
\] and conditional mutual information is the average relative entropy of the conditional joint kernel from the product of its two conditional marginals.

The stopped sigma-field associated with $(\cF_t)$ is \[ \cF_\tau :=\{A:A\cap\{\tau\leq t\}\in\cF_t \text{ for every }t\in\mathbb N_0\}. \] Measurability of $U$ with respect to $\cF_\tau$ is the formal meaning of a causal variable-length encoder: $U$ may depend on the source information, the seed, the observations acquired, and $\tau$, but not on future observations or on the branch.  The seed is jointly independent of $(\Theta,\Omega,X_1,X_2,\ldots)$, including the channel noise.

For clarity, the main symbols and their roles are as follows.
\begin{description}
\item[$\Theta,M$.] The uniform semantic branch and the number of branches.
\item[$\Omega,\mathcal A_t,G_t$.] The task source, the source information
available at time $t$, and the task state.  For the continuous state,
$\Omega=Z_0$, $\mathcal A_t=\sigma(Z_0)$, and $G_t=Z_t=\phi_t(Z_0)$.
\item[$S_t(w),q_t,\Lambda_t$.] The source fiber of a reconstruction, the largest
fiber mass, and the state cost $\Lambda_t=-\log q_t$.
\item[$\overlap$.] The overlap $I(\Theta;\Omega)\leq\log M$.
\item[$X_s,\capC$.] The next evidence sample and the pointwise upper bound on
its conditional semantic information.
\item[$\tau,U,Y$.] The integer stopping time, the symbol in $[V]$, and the
observable message $Y=(\tau,U)$.
\item[$\epsilon,c_\epsilon,\chiF$.] For the continuous state, the recovery
tolerance, the baseline cube resolution $d\log(R/\epsilon)$, and the extra
log-volume contraction of a fiber after $t$ state-evolution steps.
\item[$B$.] The budget $\log V+H(\tau)\geq H(Y)$.
\end{description}

The assumptions enter the proofs in separate places.  The pointwise evidence rate (\cref{ass:evidence}) and seed exogeneity are used only for \cref{lem:stopped}. Almost-sure recovery and the fiber masses are used for the state-cost bounds, which for the continuous state need uniformity of $Z_0$ and the small-preimage condition (\cref{lem:stateinfo}). Uniformity of the branch is used in Fano's step. Convexity of $\chiF$ is first used in \cref{cor:envelope}; it is not needed for the finite converse. Independence of branch, source, and channel noise, DMC memorylessness, and matched covers are needed for attainment, not for \cref{thm:source-converse}.

\subsection{Nonlinear Continuous Dynamics}
\label{app:continuous}
The main text treats the unstable state through its linear instance in \cref{tab:instances}. For a general measurable state map $\phi_t:[-R,R]^d\to\R^d$ and $Z_t=\phi_t(Z_0)$, the fiber bound needs only a global small-preimage condition.

\begin{assumption}[Expansion profile]
\label[assumption]{ass:expansion}
There is a nonnegative $\chiF:\mathbb N_0\to\R_+$ such that for every $t$ and every $w\in\R^d$,
\begin{equation}
\vol\bigl\{z\in[-R,R]^d:\|\phi_t(z)-w\|_\infty\leq\epsilon\bigr\}\leq(2\epsilon)^de^{-\chiF(t)}.
\label{eq:smallpreimage}
\end{equation}
\end{assumption}

Diagonal expansion $\phi_t(z)=\operatorname{diag}(e^{\lambda_j(t)})z$ with $\lambda_j(t)\geq0$ gives $\chiF(t)=\sum_j\lambda_j(t)$, and isotropic expansion gives $\chiF(t)=ht$ (\cref{app:geometry}). With $\Omega=Z_0$, $\mathcal A_t=\sigma(Z_0)$, and the requirements
\begin{equation}
\Pp(\widehat\Theta\neq\Theta)\leq\delta,
\quad
\|\widehat Z-\phi_\tau(Z_0)\|_\infty\leq\epsilon\ \text{almost surely},
\label{eq:requirements}
\end{equation}
uniformity and \eqref{eq:smallpreimage} give $\Lambda_t\geq c_\epsilon+\chiF(t)$. With $\overlap=I(\Theta;Z_0)$, \cref{ass:evidence} and the state requirement then give
\begin{align}
I(\Theta;Y)&\leq\overlap+\capC\E\tau,\label{eq:stoppedinfo}\\
I(Z_0;Y)&\geq c_\epsilon+\E\chiF(\tau).\label{eq:stateinfo}
\end{align}

\begin{corollary}[Continuous-state converse and envelope]
\label[corollary]{thm:mainconverse}\label[corollary]{cor:envelope}
Let $Z_0\sim\mathrm U[-R,R]^d$. Under \cref{ass:evidence,ass:expansion}, every checkpoint policy with $\E\tau<\infty$ satisfying \eqref{eq:requirements} obeys
\begin{align}
F_\delta(M)-\overlap&\leq\capC\E\tau,\label{eq:evidencebound}\\
F_\delta(M)-\overlap+c_\epsilon+\E\chiF(\tau)&\leq B.\label{eq:checkpointbound}
\end{align}
If $\chiF$ has a finite, convex, nondecreasing extension to $[0,\infty)$ with $\chiF(0)=0$, then
\begin{equation}
A_\delta(M)\leq\sup_{t\geq0}\min\bigl\{\capC t,\ B-c_\epsilon-\chiF(t)\bigr\},
\label{eq:timing-envelope}
\end{equation}
and if also $B>c_\epsilon$ and $\capC>0$, the supremum equals $\capC t^*$, where
\begin{equation}
\capC t^*+\chiF(t^*)=B-c_\epsilon.
\label{eq:timing-crossing}
\end{equation}
\end{corollary}

Nonlinear expansion, adaptive stopping, and correlation between the branch and the state thus all stay inside the converse (\cref{app:proof-converse,app:proof-cont-envelope}). At a fixed tolerance $\epsilon$, the marginal and branch-conditioned costs of \cref{thm:source-converse} refine it further (\cref{prop:robust-overlap}).

\subsection{Core Information Lemmas}
\label{app:core-information-lemmas}

The two information charges used by the converse are formalized as follows.

\begin{lemma}[Stopped semantic information]
\label[lemma]{lem:stopped}
Under \cref{ass:evidence}, every checkpoint policy with $\E\tau<\infty$ satisfies $I(\Theta;Y\mid\Omega)\leq\capC\E\tau$, and hence $I(\Theta;Y)\leq\overlap+\capC\E\tau$; for the continuous state this is \eqref{eq:stoppedinfo}.
\end{lemma}

\begin{lemma}[Information required to identify a message-dependent small set]
\label[lemma]{lem:small-set-information}
Let $Z\sim P_Z$, let $Y$ be countable, and for every $y$ with $P_Y(y)>0$ let $S_y$ be measurable.  Suppose \[ P(Z\in S_y\mid Y=y)=1 \quad\text{and}\quad P_Z(S_y)\leq e^{-\Lambda_y} \] for some $\Lambda_y\in[0,\infty]$.  Then \[ I(Z;Y)\geq\E[\Lambda_Y]. \]
\end{lemma}

\begin{lemma}[State information required by state recovery]
\label[lemma]{lem:stateinfo}
Let $Z_0\sim\mathrm U[-R,R]^d$. Under \cref{ass:expansion} and the state requirement in \eqref{eq:requirements}, every checkpoint policy satisfies \eqref{eq:stateinfo}.
\end{lemma}

\subsection{Preliminary Conditional-Information Facts}
\label{app:preliminaries}

We record the elementary facts that are invoked repeatedly.  Proofs are included to expose the conditioning and measurability interfaces.

\begin{lemma}[Exogenous-seed invariance]
\label[lemma]{lem:seed-invariance}
Let $R$ be jointly independent of a random element $(A,B,C)$.  Then a version of the conditional kernel satisfies \[ P_{A,B\mid C,R}(\,\cdot\mid c,r) =P_{A,B\mid C}(\,\cdot\mid c) \] for $P_{C,R}$-almost every $(c,r)$.  Consequently, whenever the corresponding conditional mutual information is defined, \[ I(A;B\mid C=c,R=r)=I(A;B\mid C=c) \] for almost every $(c,r)$.
\end{lemma}

\begin{proof}
Joint independence gives the product factorization $P_{A,B,C,R}=P_{A,B,C}\otimes P_R$.  For bounded measurable test functions $f(a,b)$, $g(c)$, and $k(r)$, Fubini's theorem gives
\begin{align*}
&\E[f(A,B)g(C)k(R)]=\E[f(A,B)g(C)]\E[k(R)]\\
&\quad=\int g(c)k(r)
   \left(\int f\,dP_{A,B\mid C=c}\right)
   P_C(dc)P_R(dr).
\end{align*}
Thus $(c,r)\mapsto P_{A,B\mid C=c}$ satisfies the defining integral identity for a conditional law of $(A,B)$ given $(C,R)$.  Uniqueness of regular conditional probabilities up to $P_{C,R}$-null sets proves the kernel identity.  Its $A$ and $B$ marginals are also unchanged, so substituting the same joint and marginal kernels into the relative-entropy definition proves the mutual-information identity.
\end{proof}

\begin{lemma}[Active-coordinate information]
\label[lemma]{lem:active-coordinate}
Let $G$ be a history variable, let $A\in\sigma(G)$ be an active event, and let $X$ be a new observation.  For a symbol $\dagger$ outside the alphabet of $X$, define $\bar X=X$ on $A$ and $\bar X=\dagger$ on $A^c$.  If \[ I(\Theta;X\mid G=g)\leq c \] for almost every active history $g$, then \[ I(\Theta;\bar X\mid G)\leq c\,\Pp(A). \]
\end{lemma}

\begin{proof}
Because $A$ is determined by $G$, conditioning on $G=g$ fixes whether the coordinate is active.  At an inactive history, $\bar X$ is the constant $\dagger$, so the conditional joint kernel of $(\Theta,\bar X)$ equals the product of its marginals and its conditional mutual information is zero.  At an active history, $\bar X=X$ and its conditional mutual information is at most $c$.  Disintegrating over $G$ therefore gives
\begin{align*}
I(\Theta;\bar X\mid G)
&=\int I(\Theta;\bar X\mid G=g)P_G(dg)\\
&\leq\int c\ind_A(g)P_G(dg)=c\Pp(A).
\end{align*}
\end{proof}

\begin{lemma}[Conditional divergence for a countable message]
\label[lemma]{lem:countable-kl}
If $Y$ is countable and $P_Y(y)=p_y$, then for any random element $Z$, \[ \textstyle I(Z;Y)=\sum_{y:p_y>0}p_y D(P_{Z\mid Y=y}\|P_Z), \] with equality in $[0,+\infty]$.
\end{lemma}

\begin{proof}
For $p_y>0$, Bayes' identity gives $P_{Z,Y}(dz,\{y\})=p_yP_{Z\mid Y=y}(dz)$, whereas the corresponding product measure is $p_yP_Z(dz)$.  The Radon--Nikodym ratio on the $y$th slice is therefore $dP_{Z\mid Y=y}/dP_Z$ whenever absolute continuity holds.  If it fails on any positive-probability slice, both sides are infinite.  Otherwise, integrating the log ratio slice by slice and using monotone convergence for its positive and negative parts yields the displayed sum.  This is precisely $D(P_{Z,Y}\|P_ZP_Y)=I(Z;Y)$.
\end{proof}

\begin{lemma}[Information overlap identity]
\label[lemma]{lem:overlap-identity}
If $A$ is finite and $Y$ is discrete with finite entropy, then for every random element $Z$, \[ I(A,Z;Y) =I(A;Y)+I(Z;Y)+I(A;Z\mid Y)-I(A;Z). \] In particular, \[ I(A,Z;Y)\geq I(A;Y)+I(Z;Y)-I(A;Z). \]
\end{lemma}

\begin{proof}
The two chain rules for $I(A,Z;Y)$ give \[ I(A,Z;Y)=I(A;Y)+I(Z;Y\mid A). \] Apply the chain rule to $I(Z;A,Y)$ in the two possible orders: \[ I(Z;A)+I(Z;Y\mid A) =I(Z;Y)+I(Z;A\mid Y). \] Solving the second display for $I(Z;Y\mid A)$ and substituting into the first proves the identity.  All terms are finite: $I(A;\cdot)\leq H(A)<\infty$ and $I(Z;Y)\leq H(Y)<\infty$.  The inequality follows from nonnegativity of $I(A;Z\mid Y)$.
\end{proof}

\subsection{Geometric Checks for the Expansion Profile}
\label{app:geometry}

The abstract small-preimage assumption is the only geometric input to the finite converse.  We verify the two examples stated in the model and isolate the role of the cube boundary.  Let $D_t=\operatorname{diag}(e^{\lambda_1(t)},\ldots,e^{\lambda_d(t)})$ with all $\lambda_j(t)\geq0$.  For any reconstruction point $w$, the unconstrained preimage of its closed $L_\infty$ ball is the rectangle \[ D_t^{-1}\bigl(w+[-\epsilon,\epsilon]^d\bigr), \] whose side length in coordinate $j$ is $2\epsilon e^{-\lambda_j(t)}$.  Intersecting this rectangle with $Q=[-R,R]^d$ can only decrease volume.  Hence
\begin{align*}
&\vol\{z\in Q:
\|D_tz-w\|_\infty\leq\epsilon\}\\
&\quad\leq\prod\limits_{j=1}^d2\epsilon e^{-\lambda_j(t)}=(2\epsilon)^d
  \exp\left\{-\sum\limits_{j=1}^d\lambda_j(t)\right\}.
\end{align*}
Thus $\chiF(t)=\sum_j\lambda_j(t)$ is valid even for balls that meet the boundary of the expanded cube.  In the isotropic case $D_t=a^tI_d$, every $\lambda_j(t)=t\log a$, and therefore $\chiF(t)=dt\log a=\insth t$.

A global co-Lipschitz condition gives another direct certificate. Suppose that for some $\gamma_t\geq0$, \[ \|\phi_t(z)-\phi_t(z')\|_\infty \geq e^{\gamma_t/d}\|z-z'\|_\infty \quad\text{for all }z,z'\in Q. \] Any two points in the preimage of an $\epsilon$-ball around $w$ then have $L_\infty$ distance at most $2\epsilon e^{-\gamma_t/d}$. Such a set is contained in an axis-aligned cube with that side length, so its volume is at most $(2\epsilon)^d e^{-\gamma_t}$. Hence \cref{ass:expansion} holds with $\chiF(t)=\gamma_t$. The global quantifier over pairs of initial states is essential; a derivative or trajectory estimate along one realized path does not imply the all-centers preimage bound.

At $t=0$ in the isotropic model, the largest preimage volume is $(2\epsilon)^d$ when the tolerance ball lies inside $Q$.  Comparing it with the cube volume $(2R)^d$ gives the baseline $c_\epsilon=d\log(R/\epsilon)$. The restriction $0<\epsilon\leq R$ ensures $c_\epsilon\geq0$.  If $\epsilon=R$ and $t=0$, one center at the origin serves the entire cube and the baseline cost is zero, as the formula states.

\paragraph{A locally expanding counterexample.} The tent map $T(z)=R-2|z|$ maps $[-R,R]$ onto itself with $|T'|=2$ almost everywhere, so its iterates have Lyapunov exponent $\log2$. Each of the $2^t$ branches of $T^t$ maps an interval of length $2^{1-t}R$ affinely onto $[-R,R]$, so the preimage of an interval of length $2\epsilon$ inside $[-R,R]$ has length $2\epsilon$ for every $t$, and \cref{ass:expansion} holds only with $\chiF\equiv0$.

\subsection{Proof of \cref{lem:stopped}}
\label{app:proof-stopped}
Branch information can reach $Y$ through the source, through the acquired evidence, and through the decision to stop.  The first contributes $\overlap$; the padded process below carries the other two.

We write the proof for the continuous state, $\Omega=Z_0$.  For a general source, replace $Z_0$ by $\Omega$ and use $\cF_t\subseteq\sigma(\Omega,R_{\rm pol},X^t)$; no step uses the structure of $\Omega$. Steps~2--5 bound $I(\Theta;Y\mid\Omega,R_{\rm pol})$, which dominates $I(\Theta;Y\mid\Omega)$ because the seed is independent of $(\Theta,\Omega)$.

\paragraph{Step 1: freeze only exogenous policy randomness.}
We take $R_{\rm pol}$ to contain all private randomization used by the policy. Thus, after conditioning on $R_{\rm pol}=r$, the stopping and encoding rules are deterministic functions of the observations available to them. By the seed's joint independence from the entire environment tuple, the regular conditional kernel of $(\Theta,X_s)$ given $(X^{s-1},Z_0,R_{\rm pol}=r)$ equals the corresponding kernel without $R_{\rm pol}$. Consequently, for almost every $(x^{s-1},z,r)$,
\begin{equation}
I(\Theta;X_s\mid X^{s-1}=x^{s-1},Z_0=z,R_{\rm pol}=r)
\leq \capC.
\label{eq:seeded-rate}
\end{equation}
This is the unseeded bound of \cref{ass:evidence}, by \cref{lem:seed-invariance}.

To relate the null sets precisely, let $N_s$ be the $P_{X^{s-1},Z_0}$-null set on which the pointwise evidence condition may fail. Joint independence implies \[ P\bigl((X^{s-1},Z_0)\in N_s, R_{\rm pol}\in\mathcal R\bigr)=0. \] Restricting this law to any active event cannot put positive mass on $N_s$. Thus adaptive selection cannot force the proof onto histories excluded by the almost-everywhere qualification in \cref{ass:evidence}.

Since $R_{\rm pol}$ is jointly independent of $(\Theta,Z_0)$,
\begin{align*}
I(\Theta;Y)
&\leq I(\Theta;Y,Z_0,R_{\rm pol})\\
&=I(\Theta;Z_0,R_{\rm pol})
  +I(\Theta;Y\mid Z_0,R_{\rm pol})\\
&=\overlap+I(\Theta;Y\mid Z_0,R_{\rm pol}).
\end{align*}
The initial inequality is ordinary data processing under the projection $(Y,Z_0,R_{\rm pol})\mapsto Y$.  The final equality uses $I(\Theta;Z_0,R_{\rm pol})=I(\Theta;Z_0)=\overlap$, because seed exogeneity also implies $I(\Theta;R_{\rm pol}\mid Z_0)=0$.

\paragraph{Step 2: encode a random horizon by padding.}
It remains to bound the last term. Let $\dagger$ be a symbol outside the observation alphabet, define the active event \( A_s:=\{\tau\geq s\}=\{\tau>s-1\},\) and pad the stopped stream by \(\bar X_s:=
\begin{cases}
X_s,&A_s,\\
\dagger,&A_s^c.
\end{cases}
\) 

Also set \( \mathcal G_{s-1}:= \sigma(Z_0,R_{\rm pol},\bar X_1,\ldots,\bar X_{s-1}). \) Because $\tau$ is a stopping time for $\cF_t=\sigma(Z_0,R_{\rm pol},X^t)$, the decision whether to request observation $s$ is made at time $s-1$. Consequently $A_s\in\mathcal G_{s-1}$. This includes $s=1$: whether the policy stops at time zero is a function of $(Z_0,R_{\rm pol})$. On $A_s$, the padded history equals the actual history, $\bar X^{s-1}=X^{s-1}$; on $A_s^c$, $\bar X_s$ is deterministic.

Here is the measurability argument in detail.  If a dagger already occurs in $\bar X^{s-1}$, then the policy has stopped and $A_s$ is false.  If no dagger occurs, the padded and unpadded histories agree through $s-1$.  The stopping time property gives $\{\tau\leq s-1\}\in\sigma(Z_0,R_{\rm pol},X^{s-1})$, so its complement $A_s$ is determined by this common history.  Combining the two cases makes $A_s$ measurable with respect to $\mathcal G_{s-1}$.

\paragraph{Step 3: charge each active coordinate.}
To make the conditioning step explicit, disintegrate conditional mutual information over $\mathcal G_{s-1}$. For a history value $g$, let $J_s(g)$ denote the conditional relative entropy between the joint kernel of $(\Theta,\bar X_s)$ and the product of its marginals. At an inactive history $J_s(g)=0$. At an active history $g=(z,r,x^{s-1})$, the event $A_s$ is already fixed by $g$, so conditioning on activity introduces no further selection; by \eqref{eq:seeded-rate}, $J_s(g)\leq\capC$. Hence
\begin{align}
I(\Theta;\bar X_s\mid\mathcal G_{s-1})
&=\int J_s(g)\,P_{\mathcal G_{s-1}}(dg)\notag\\
&\leq \capC\Pp(A_s)
=\capC\Pp(\tau\geq s).
\label{eq:active-step}
\end{align}
This is \cref{lem:active-coordinate} with $G=(Z_0,R_{\rm pol},\bar X^{s-1})$.

\paragraph{Step 4: sum active coordinates and pass to the limit.}
For each finite $n$, the chain rule now gives
\begin{align*}
I(\Theta;\bar X^n\mid Z_0,R_{\rm pol})
&=\sum_{s=1}^n
I(\Theta;\bar X_s\mid\mathcal G_{s-1})\\
&\leq\capC\sum_{s=1}^n\Pp(\tau\geq s)
=\capC\E[\tau\wedge n].
\end{align*}
The last equality is pointwise before taking expectations: \[ \tau\wedge n=\sum_{s=1}^n\ind\{\tau\geq s\} \qquad(\tau\in\mathbb N_0). \] Mutual information with the increasing sequence $\bar X^n$ converges to that with $\bar X^\infty$, and monotone convergence gives $\E[\tau\wedge n]\uparrow\E\tau$. Therefore \[ I(\Theta;\bar X^\infty\mid Z_0,R_{\rm pol}) \leq\capC\E\tau. \] For completeness, continuity in the observation sigma-field follows here without an extended-valued subtlety because $\Theta$ is finite.  The posterior probabilities \[ P(\Theta=\theta\mid Z_0,R_{\rm pol},\bar X^n), \qquad \theta\in[M], \] are bounded martingales and converge almost surely and in $L^1$ to the posterior given the sigma-field generated by the full padded sequence.  The finite-alphabet entropy function is bounded and continuous, so dominated convergence gives convergence of the corresponding conditional entropies. Subtracting each from $H(\Theta\mid Z_0,R_{\rm pol})$ proves the asserted mutual-information convergence.  Monotone convergence on the right applies because $\tau\wedge n\uparrow\tau$.

\paragraph{Step 5: recover every checkpoint observable from the padding.}
Finally, $\tau$ is recoverable from the location of the first padding symbol, and $U$ is measurable with respect to the stopped observations once $(Z_0,R_{\rm pol})$ is fixed. The encoder has no other access to $\Theta$. Thus conditional data processing yields \[ I(\Theta;Y\mid Z_0,R_{\rm pol}) \leq I(\Theta;\bar X^\infty\mid Z_0,R_{\rm pol}), \] which proves \eqref{eq:stoppedinfo}.

More explicitly, on $\{\tau=t\}$ the first dagger occurs at coordinate $t+1$.  Because $U$ is $\cF_\tau$-measurable and the horizon is countable, there are measurable functions $u_t$ such that \[ U=u_t(Z_0,R_{\rm pol},X^t) \quad\text{on }\{\tau=t\}. \] Combining the $u_t$ over all $t$ makes $(\tau,U)$ a measurable function of $(Z_0,R_{\rm pol},\bar X^\infty)$.  Conditional on the first two coordinates, we therefore have the Markov chain \[ \Theta\longrightarrow\bar X^\infty\longrightarrow Y, \] which is the exact data-processing statement used above.

\subsection{Proofs of \cref{lem:small-set-information,lem:stateinfo}}
\label{app:proof-state}
\begin{proof}
Fix a positive-probability message $y$ and write $\mu_y=P_{Z\mid Y=y}$.  Apply the measurable binary map \[ \pi_y(z)=\ind\{z\in S_y\} \] to both $\mu_y$ and $P_Z$.  Relative entropy contracts under measurable maps, so \[ D(\mu_y\|P_Z) \geq D(\mu_y\pi_y^{-1}\|P_Z\pi_y^{-1}). \] The first pushforward is the point mass at one because $\mu_y(S_y)=1$.  The second is $\operatorname{Bernoulli}(P_Z(S_y))$.  Therefore
\begin{align*}
D(\mu_y\|P_Z)
&\geq
D\left(\delta_1\middle\|
  \operatorname{Bernoulli}(P_Z(S_y))\right)\\
&=\log\frac1{P_Z(S_y)}
\geq \Lambda_y.
\end{align*}
If $P_Z(S_y)=0$, the binary divergence is $+\infty$ and the same inequality holds in extended values.  Averaging over $y$ and using \cref{lem:countable-kl} gives
\begin{align*}
I(Z;Y)
&\textstyle=\sum_yP_Y(y)D(\mu_y\|P_Z)\\
&\textstyle\geq\sum_yP_Y(y)\Lambda_y
=\E[\Lambda_Y].
\end{align*}
\end{proof}

For a general source, take $Z=\Omega$ and, for $y=(t,u)$, the fiber $S_y=S_t(\widehat G(y))$ of the received reconstruction.  Almost-sure recovery gives $1=\Pp(\Omega\in S_Y)=\sum_yP_Y(y)\Pp(\Omega\in S_y\mid Y=y)$, and since every term is at most one, $\Pp(\Omega\in S_y\mid Y=y)=1$ for every message of positive probability.  As $P_\Omega(S_y)\leq q_t=e^{-\Lambda_t}$, the lemma gives $I(\Omega;Y)\geq\E \Lambda_\tau$; conditioning on $\Theta=\theta$ gives $I(\Omega;Y\mid\Theta)\geq\E \Lambda_{\Theta,\tau}$ in the same way.  These are the state bounds in the proof of \cref{thm:source-converse}.

For \cref{lem:stateinfo}, take $Z=Z_0$ and the fiber \[ S_y=\{z\in[-R,R]^d:\|\phi_t(z)-\widehat Z(t,u)\|_\infty\leq\epsilon\}. \] Almost-sure state recovery gives the first premise as above, and uniformity with the expansion profile gives \[ P_{Z_0}(S_y)=\frac{\vol(S_y)}{(2R)^d} \leq\frac{(2\epsilon)^de^{-\chiF(t)}}{(2R)^d} =\exp\{-c_\epsilon-\chiF(t)\}. \] The lemma with $\Lambda_y=c_\epsilon+\chiF(t)$ yields $I(Z_0;Y)\geq c_\epsilon+\E\chiF(\tau)$, which is \eqref{eq:stateinfo}.

\subsection{Proof of \cref{thm:mainconverse}}
\label{app:proof-converse}
\paragraph{Step 1: derive the exact Fano requirement.}
Let $E=\ind\{\widehat\Theta\neq\Theta\}$ and $p_e=\Pp(E=1)\leq\delta$.  Conditional on $(Y,E=0)$, the branch equals the decoder output and has zero entropy.  Conditional on $(Y,E=1)$, it can take at most the other $M-1$ values.  Therefore
\begin{align*}
H(\Theta\mid Y)
&\leq H(E\mid Y)+H(\Theta\mid E,Y)\\
&\leq h_2(p_e)+p_e\log(M-1).
\end{align*}
The first line follows because $E$ is a function of $(\Theta,Y)$, so $H(\Theta,E\mid Y)=H(\Theta\mid Y)$.  The function \[ \psi(p)=h_2(p)+p\log(M-1) \] has derivative $\psi'(p)=\log((1-p)(M-1)/p)$ and is nondecreasing on $[0,1-1/M]$.  The standing restriction $p_e\leq\delta\leq1-1/M$ hence permits replacing $p_e$ by $\delta$. Because $\widehat\Theta$ is a function of $Y$, Fano's inequality gives \[ H(\Theta\mid Y) \leq h_2(\delta)+\delta\log(M-1). \] Since $H(\Theta)=\log M$, this is $I(\Theta;Y)\geq F_\delta(M)$. Combining it with \cref{lem:stopped} and subtracting $\overlap$ proves \eqref{eq:evidencebound}.

\paragraph{Step 2: bound the complete observable message entropy.}
For the checkpoint bound, the observable message is discrete and satisfies \[ H(Y)=H(\tau)+H(U\mid\tau) \leq H(\tau)+\log V=B. \] More explicitly,
\begin{align*}
H(U\mid\tau)
&\textstyle=\sum_t\Pp(\tau=t)H(U\mid\tau=t)\\
&\textstyle\leq\sum_t\Pp(\tau=t)\log V=\log V.
\end{align*}
The encoder may use a different distribution on $[V]$ at every stopping time.

\paragraph{Step 3: combine branch and state information once.}
The chain rule identity needed to combine semantic and state information is
\begin{align*}
&I(\Theta,Z_0;Y)
=I(\Theta;Y)+I(Z_0;Y\mid\Theta)\\
&\quad=I(\Theta;Y)+I(Z_0;Y)+I(Z_0;\Theta\mid Y)-I(Z_0;\Theta)\\
&\quad\geq I(\Theta;Y)+I(Z_0;Y)-\overlap.
\end{align*}
This is \cref{lem:overlap-identity} with $(A,Z)=(\Theta,Z_0)$.  The last step uses $I(Z_0;\Theta\mid Y)\geq0$.

Moreover, $I(\Theta,Z_0;Y)\leq H(Y)$ because $Y$ is discrete. Using Fano and \cref{lem:stateinfo} therefore gives \[ B\geq H(Y)\geq I(\Theta,Z_0;Y) \geq F_\delta(M)+c_\epsilon+\E\chiF(\tau)-\overlap. \] This is \eqref{eq:checkpointbound}.

Every term in this chain is well-defined and finite for a feasible finite-budget policy.  In particular, if the state-information lemma initially returns $I(Z_0;Y)=+\infty$, then $I(Z_0;Y)\leq H(Y)\leq B<\infty$ is an immediate contradiction, showing that no such policy exists.  Otherwise all terms in \cref{lem:overlap-identity} are finite.  This completes the proof.

\begin{proposition}[Resolution-aware max converse]
\label[proposition]{prop:robust-overlap}
In the continuous-state model, let $S_t(w)=\{z:\|\phi_t(z)-w\|_\infty\leq\epsilon\}$ and define \[
\begin{aligned}
\Lambda_t&\textstyle=-\log\sup_wP_{Z_0}(S_t(w)),\\
\Lambda_{\theta,t}&\textstyle=-\log\sup_wP_{Z_0\mid\Theta=\theta}(S_t(w)).
\end{aligned}
\] Every feasible policy satisfies \[ B\geq F_\delta(M)+\max\left\{\E \Lambda_\tau-\overlap,\ \E \Lambda_{\Theta,\tau}\right\}. \]
\end{proposition}

\begin{table}[t]
\centering
\small
\begin{tabular}{lr}
\toprule
Quantity & Nats \\
\midrule
Shannon overlap $\kappa$ & 0.130812 \\
Marginal state price & 2.079442 \\
Conditional state price & 2.079442 \\
Marginal-overlap arm & 2.079442 \\
Branch-conditioned arm & 2.210254 \\
Strict arm gap & 0.130812 \\
\bottomrule
\end{tabular}
\caption{Bounds for the 16-point source. The conditional bound exceeds the marginal bound by $\kappa=0.130812$ nats.}
\label{tab:overlap-witness-audit}
\end{table}

\subsection{Proof of \cref{prop:robust-overlap}}
\label{app:proof-robust-overlap}
We use the small-set argument with probability rather than volume.  If a probability measure $\mu$ is supported on a measurable set $S$, then for any reference probability $Q$, \[ D(\mu\|Q)\geq-\log Q(S). \] Indeed, data processing under the indicator of $S$ reduces the left-hand side to the binary divergence between probability one and $Q(S)$.  The claim also covers $Q(S)=0$ in extended values.

For a positive-probability message $y=(t,u)$, almost-sure state recovery supports $P_{Z_0\mid Y=y}$ on $S_t(\widehat Z(y))$.  Applying the displayed bound and averaging over the countable message gives \[ I(Z_0;Y)\geq\E \Lambda_\tau. \] The overlap identity and Fano therefore imply \[ I(\Theta,Z_0;Y) \geq I(\Theta;Y)+I(Z_0;Y)-\overlap \geq F_\delta(M)+\E \Lambda_\tau-\overlap. \]

For the conditional arm, fix any branch $\theta$ of positive prior probability.  Every positive-probability conditional atom $Y=(t,u)$ supports $P_{Z_0\mid\Theta=\theta,Y=(t,u)}$ on the same fiber.  Applying the small-set bound against $P_{Z_0\mid\Theta=\theta}$, then averaging first over $Y\mid\Theta=\theta$ and then over $\Theta$, yields \[ I(Z_0;Y\mid\Theta)\geq\E \Lambda_{\Theta,\tau}. \] Thus the other chain-rule order gives \[ I(\Theta,Z_0;Y) =I(\Theta;Y)+I(Z_0;Y\mid\Theta) \geq F_\delta(M)+\E \Lambda_{\Theta,\tau}. \] Finally $B\geq H(Y)\geq I(\Theta,Z_0;Y)$.  Taking the larger of the two valid lower bounds proves the proposition.  No comparison between marginal and conditional covering numbers is used.

\paragraph{When the conditional bound is stronger.}

Consider 16 equally likely points on a line, spaced so that a radius-$1/2$ interval can cover any adjacent pair but no three points. For a binary branch, let the posterior probability of branch 1 alternate between $3/4$ and $1/4$ across the points. Each adjacent pair has mass $1/8$ both marginally and conditional on either branch. Thus both state costs in \cref{tab:overlap-witness-audit} equal $\log 8$. Since $F_{1/4}(2)=\overlap=0.130812$ nats, the overlap correction cancels the branch requirement in the marginal bound. The conditional bound therefore exceeds it by $\overlap$. Sending the point index costs $\log 16=2.772589$ nats, recovers the state exactly, and gives MAP branch error $1/4$ at every point.

\subsection{State-Recovery Failures}
\label{app:recovery-failure}
If state recovery fails with probability $\rho$, the unconditional state-information bound becomes \[ I(\Omega;Y)\geq\E[\ind_{\mathcal S}\Lambda_\tau]-h_2(\rho). \] Indeed, for each message $y=(t,u)$ put $p_y=\Pp(\mathcal S\mid Y=y)$ and $q_y=\Pp_\Omega(S_t(\widehat G(y)))\leq e^{-\Lambda_t}$.  Applying data processing to the indicator of this fiber gives \[ D(P_{\Omega\mid Y=y}\Vert P_\Omega)\geq d_{\rm KL}(p_y\Vert q_y) \geq p_y\Lambda_t-h_2(p_y). \] Averaging over $Y$ and using concavity of $h_2$ yields the displayed bound, because $\E[p_Y\Lambda_\tau]=\E[\ind_{\mathcal S}\Lambda_\tau]$ and $H(\mathcal S\mid Y)\leq h_2(\rho)$.  Zero-mass cases use the usual extended-value convention.  The rest of the proof of \cref{thm:source-converse} is unchanged, so \eqref{eq:source-budget-marginal} holds with $\E \Lambda_\tau$ replaced by $\E[\ind_{\mathcal S}\Lambda_\tau]-h_2(\rho)$.

\subsection{Proof of \cref{cor:linear}}
\label{app:proof-envelope}
Set $a:=F_\delta(M)-\overlap$, $A:=[a]_+=A_\delta(M)$, and $\bar\tau:=\E\tau$. \Cref{thm:source-converse} and \cref{ass:fiber-growth} give
\begin{equation}
a\leq\capC\bar\tau,
\qquad
a\leq B-\E\Lambda_\tau\leq B-c-h\bar\tau.
\label{eq:window-untruncated}
\end{equation}
The proof of \cref{thm:source-converse} also gives $B\geq H(Y)\geq I(\Omega;Y)\geq\E\Lambda_\tau\geq c+h\bar\tau$, so both right-hand sides are nonnegative, and \eqref{eq:window-untruncated} holds with $a$ replaced by $A$:
\begin{equation}
A\leq\capC\bar\tau,
\qquad
A\leq B-c-h\bar\tau.
\label{eq:window-truncated}
\end{equation}
Multiplying the first inequality by $h$ and the second by $\capC$ and adding gives $(\capC+h)A\leq\capC(B-c)$. Hence \[ \textstyle F_\delta(M)=\overlap+a\leq\overlap+A\leq\overlap+\frac{\capC}{\capC+h}(B-c), \] which is \eqref{eq:linear-load}. If $\capC>0$ and $A>0$, \eqref{eq:window-truncated} rearranges to $A/\capC\leq\bar\tau\leq(B-c-A)/h$, which is \eqref{eq:mean-window}; its endpoints are ordered exactly when $(\capC+h)A\leq\capC(B-c)$, which for $A=a>0$ is \eqref{eq:linear-load}. Finally, $h_2(\delta)\leq\log2$ and $\log(M-1)\leq\log M$ give $F_\delta(M)\geq(1-\delta)\log M-\log2$, and combining this with \eqref{eq:linear-load} gives \eqref{eq:semantic-floor}.

\subsection{Proof of the Envelope in \cref{thm:mainconverse}}
\label{app:proof-cont-envelope}
\paragraph{Step 1: retain the state-only feasibility constraint.}
Set \[ a:=F_\delta(M)-\overlap, \qquad A:=[a]_+, \qquad \bar\tau:=\E\tau. \] \Cref{thm:mainconverse} gives the two untruncated inequalities
\begin{equation}
a\leq\capC \bar\tau,
\qquad
a\leq B-c_\epsilon-\E\chiF(\tau).
\label{eq:untruncated-pair}
\end{equation}
Passing from $a$ to its positive part in the second inequality requires a separate nonnegativity argument. By \cref{lem:stateinfo} and the message entropy bound,
\begin{equation}
B\geq H(Y)\geq I(Z_0;Y)
\geq c_\epsilon+\E\chiF(\tau).
\label{eq:reset-only-budget}
\end{equation}
Thus both right-hand sides in \eqref{eq:untruncated-pair} are nonnegative. If $a<0$, then $A=0$ is bounded by them; if $a\geq0$, then $A=a$ and \eqref{eq:untruncated-pair} applies directly. Hence
\begin{equation}
A\leq\capC \bar\tau,
\qquad
A\leq B-c_\epsilon-\E\chiF(\tau).
\label{eq:truncated-pair}
\end{equation}

\paragraph{Step 2: reduce adaptive timing to its mean.}
The continuous extension of $\chiF$ is convex and $\tau$ is integrable. Equation \eqref{eq:reset-only-budget} also ensures $\E\chiF(\tau)<\infty$ for any feasible finite-budget policy. Jensen's inequality therefore yields \[ \E\chiF(\tau)\geq\chiF(\E\tau)=\chiF(\bar\tau). \] Substitution into \eqref{eq:truncated-pair} gives \[ A\leq\min\{\capC \bar\tau,B-c_\epsilon-\chiF(\bar\tau)\}. \] The actual mean $\bar\tau$ is one candidate in the supremum over $t\geq0$, which proves \eqref{eq:timing-envelope}.

Since $\bar\tau$ need not be an integer, the continuous extension of $\chiF$ is what makes $\bar\tau$ a candidate in the supremum.

\paragraph{Step 3: locate the continuous intersection.}
For the intersection claim, put $\Delta=B-c_\epsilon>0$. The function $f_1(t)=\capC t$ is increasing and $f_2(t)=\Delta-\chiF(t)$ is nonincreasing. Moreover, \[ f_1(t)-f_2(t)=\capC t+\chiF(t)-\Delta \] is continuous and strictly increasing, is negative at zero, and tends to infinity because $\capC>0$. It has a unique zero $t^*$. For $t<t^*$ the minimum is $f_1(t)$, while for $t>t^*$ it is $f_2(t)$; consequently the maximum is attained at the intersection and equals $\capC t^*$.

For $\chiF(t)=\insth t$, Step~3 gives $t^*=(B-c_\epsilon)/(\capC+\insth)$ and the value $\capC(B-c_\epsilon)/(\capC+\insth)$, in agreement with \cref{cor:linear} for $c=c_\epsilon$.

\subsection{A Self-Contained DMC Coding Ingredient}
\label{app:dmc-lemma}

We first prove the precise channel-coding fact needed for achievability.  It includes random coding, deterministic-code selection, expurgation, and the exact target cardinality.

\begin{lemma}[DMC coding with vanishing maximal error]
\label[lemma]{lem:dmc-code}
Let $W(x\mid q)$ be a DMC with finite input and output alphabets and Shannon capacity $\capC$.  For every rate $0<R_c<\capC$ and all sufficiently large block lengths $t$, there are deterministic maps \[ f_t:[M_t]\to\mathcal Q^t, \qquad g_t:\mathcal X^t\to[M_t], \qquad M_t=\lfloor e^{R_ct}\rfloor, \] whose maximal decoding error tends to zero as $t\to\infty$.
\end{lemma}

\begin{proof}
Choose an intermediate rate $R_1$ satisfying $R_c<R_1<\capC$.  By the definition of finite-alphabet DMC capacity, there is an input law $P_Q$ for which \[ I_Q:=I(Q;X)>R_1, \qquad Q\sim P_Q,\quad X\sim W(\cdot\mid Q). \] Let $P_X$ be the induced output law and define one-use information density on the support of $P_Q(q)W(x\mid q)$ by \[ \imath(q;x)=\log\frac{W(x\mid q)}{P_X(x)}. \] 
For a block, memorylessness gives \(\imath(q^t;x^t)=\sum_{s=1}^t\imath(q_s;x_s).\) The random variable $\imath(Q;X)$ has finite support on events of positive joint probability and hence is integrable with mean $I_Q$.

Generate a random codebook with $M'_t=\lfloor e^{R_1t}\rfloor$ codewords, independently drawing every codeword from $P_Q^{\otimes t}$.  Let \[ \zeta=\frac{I_Q-R_1}{3}>0, \qquad \gamma_t=\log M'_t+t\zeta. \] The threshold decoder outputs the unique index $m$ satisfying $\imath(Q^t(m);x^t)>\gamma_t$; if there is none or more than one, it declares an error.  Conditional on message $m$ being sent, an error is contained in the union of two events:
\begin{align*}
\mathcal E_{0,m}
&=\{\imath(Q^t(m);X^t)\leq\gamma_t\},\\
\mathcal E_{1,m}
&=\{\exists j\neq m:
       \imath(Q^t(j);X^t)>\gamma_t\}.
\end{align*}
For the transmitted codeword and channel output, the weak law of large numbers gives \[ \frac1t\imath(Q^t(m);X^t)\longrightarrow I_Q \quad\text{in probability}. \] On the other hand, \[ \frac{\gamma_t}{t} \longrightarrow R_1+\zeta<I_Q, \] so $\Pp(\mathcal E_{0,m})\to0$, averaged over the random codebook.

For a false codeword $\bar Q^t\sim P_Q^{\otimes t}$ independent of a fixed output $x^t$ with $P_X^{\otimes t}(x^t)>0$, Markov's inequality gives
\begin{align*}
&\Pp\bigl(\imath(\bar Q^t;x^t)>\gamma_t\bigr)
\leq e^{-\gamma_t}
  \E_{\bar Q^t}e^{\imath(\bar Q^t;x^t)}\\
&\quad=e^{-\gamma_t}
  \prod_{s=1}^t
  \sum_qP_Q(q)\frac{W(x_s\mid q)}{P_X(x_s)}=e^{-\gamma_t}.
\end{align*}
The middle product equals one by the definition of $P_X$.  A union bound over the other $M'_t-1$ codewords therefore yields \[ \Pp(\mathcal E_{1,m}) \leq(M'_t-1)e^{-\gamma_t} \leq e^{-t\zeta}. \] Consequently the expectation, over random codebooks, of the uniform-message average error tends to zero.  At least one deterministic codebook has average error $\bar e_t\to0$.

For that deterministic code, let $e_m$ be the conditional error of message $m$.  Markov's inequality for the finite list $(e_m)$ shows that at least $M'_t/2$ messages satisfy $e_m\leq2\bar e_t$.  Retain those messages.  The same decoder with all discarded indices removed has no larger error on a retained message, so the resulting subcode has maximal error at most $2\bar e_t\to0$.  Finally, \[ \frac{M'_t/2}{\lfloor e^{R_ct}\rfloor} \asymp e^{(R_1-R_c)t}/2\longrightarrow\infty. \] For all sufficiently large $t$, the retained set therefore contains at least $M_t=\lfloor e^{R_ct}\rfloor$ messages.  Taking any $M_t$ of them and relabeling proves the claim with the exact stated cardinality.
\end{proof}

The lemma uses only a finite DMC, not the source or checkpoint model.  Its maximal-error conclusion is stronger than needed for a uniform branch prior, but makes the semantic guarantee insensitive to the selected branch.  The strict rate slack is what pays both the expurgated factor of two and all integer rounding.

\subsection{Product Construction for \cref{thm:fiber-capacity}}
\label{app:product}
Attainment in \cref{thm:fiber-capacity} uses one deterministic checkpoint that indexes a decoded branch together with a state cell.  Fix a time $t$, a code $(f_t,\mathrm{dec}_t)$ for $W$ with $M_t$ messages and maximal error $\delta_t$ (\cref{lem:dmc-code}), and a matched cover $(Q_t,\gamma_t)$ from \cref{ass:matched-covers}.  The sender stops at $\tau=t$ and sends
\begin{equation}
U=\iota_t\bigl(\mathrm{dec}_t(X^t),Q_t(\Omega)\bigr),
\qquad
\iota_t(\theta,i)=(\theta-1)N_t+i,
\label{eq:checkpoint-product-encoder}
\end{equation}
where $\iota_t:[M_t]\times[N_t]\to[M_tN_t]$ is a bijection.  Both arguments are $\cF_t$-measurable, so $U$ is.  The receiver inverts $\iota_t$ to $(\theta,i)$ and outputs $\widehat\Theta=\theta$ and $\widehat G=\gamma_t(i)$.  State recovery is certain by \cref{ass:matched-covers}, the branch error is at most $\delta_t$, $H(\tau)=0$, and $B=\log M_t+\log N_t$.  With $M_t=\lfloor e^{rt}\rfloor$ for $0<r<\capC$, \cref{lem:dmc-code} gives $\delta_t\to0$ and $B=(r+h)t+o(t)$, which proves attainment in \cref{thm:fiber-capacity}.  The checkpoint in the proof of \cref{thm:checkpoint-exponent} uses the same product with an optimal $L_B$-message code in place of $(f_t,\mathrm{dec}_t)$.

\subsection{Proof of the Kraft--Channel Bound and Fixed-Alphabet Ceiling}
\label{app:proof-checkpoint-kraft}
We first record three elementary properties of the finite-block channel quantity.  For a uniform $\ell$-message code, $g_t(\ell)=\ell P_{\rm c}^\star(\ell,t)$ is the largest total correct mass \[ \sum_{j=1}^{\ell}P(\widehat J=j\mid J=j). \] It is nondecreasing in $\ell$: extend any $\ell$-message code by one arbitrary codeword and let the decoder never output the new label.  Also $0\leq g_t(\ell)\leq\ell$.  The least concave majorant has the finite representation \[
\begin{aligned}
\overline g_t(x) &=\max_{\lambda_0,\ldots,\lambda_M}
\sum_{j=0}^M\lambda_jg_t(j),\\
&\textstyle\hspace{5mm}\text{subject to }\lambda_j\geq0,\quad \sum_j\lambda_j=1,\quad \sum_jj\lambda_j=x.
\end{aligned}
\] An extreme maximizer uses at most two integer points.  This representation also shows that $\overline g_t$ is nondecreasing: from a random integer $L$ of mean $x<M$, replace $L$ by $M$ with probability $(y-x)/(M-x)$; the new mean is $y$ and $g_t$ cannot decrease.  Since the identity function is a concave majorant, \[ 0\leq\overline g_t(x)\leq x. \] At $t=0$, $P_{\rm c}^\star(\ell,0)=1/\ell$ for $\ell\geq1$ and $g_0(0)=0$, so $\overline g_0(x)=\min\{x,1\}$.

Fix a time $t$ and let $\Omega$ denote the source realization. For payload $u$, let $S_{t,u}:=S_t(\widehat G(t,u))$ be the fiber of the receiver's state reconstruction from $(t,u)$. By \cref{ass:fiber-growth}, $P_\Omega(S_{t,u})\leq q_t\leq e^{-c-ht}$.

\paragraph{The unrestricted channel bound.}
Condition on $\Omega=\omega$. Outside a null set, the policy seed remains independent of the uniform branch and DMC noise. Given $(\omega,R_{\rm pol})$, map $X^t$ to $\widehat\Theta(t,U)$ if the policy stops at $t$ and the decoded source reconstruction is successful for $\omega$, and to an abstention symbol otherwise. Causality makes this a randomized partial $t$-use decoder. Replacing abstention by an arbitrary branch and selecting the best seed realization cannot lower average correctness. Hence \[ P(\mathcal E,\tau=t\mid\Omega=\omega)\leq P_{\rm c}^\star(M,t). \] Integration proves the first arm of \cref{thm:checkpoint-kraft}, including $t=0$.

\paragraph{The source-fiber range bound.}
At a fixed source realization define \[
\begin{aligned}
\mathcal L_t(\omega)&=\{\widehat\Theta(t,u):u\in[V],\ \omega\in S_{t,u}\},\\
L_t(\omega)&=|\mathcal L_t(\omega)|.
\end{aligned}
\] Distinct labels are counted once, so $0\leq L_t(\omega)\leq\min\{M,V\}$. The joint-success event requires the decoded source fiber to contain $\omega$, so every successful output is represented in $\mathcal L_t(\omega)$. The corresponding partial decoder therefore has range contained in $\mathcal L_t(\omega)$ on that event. If $L_t(\omega)=\ell\geq1$, its $\ell$ possible correct labels and DMC input prefixes form an $\ell$-message subcode, whose total correct mass is at most $g_t(\ell)$. Thus \[ P(\mathcal E,\tau=t\mid\Omega=\omega)\leq\frac1M g_t(L_t(\omega)). \] Each payload contributes to one source fiber, and so Fubini and the fiber-mass bound give \[ \E L_t(\Omega)\leq\sum_{u=1}^VP_\Omega(S_{t,u})\leq Vq_t. \] The concave majorant, Jensen, and monotonicity yield the second arm of the theorem. This argument includes randomized policies, null sections, and $L_t=0$. Because $\tau$ is almost surely finite, the disjoint events $\{\tau=t\}$ sum to success.  Monotone convergence proves the theorem's series.  Finally $\overline g_t(x)\leq x$, so \[ P(\mathcal E) \leq\frac VM\sum_{t\geq0}q_t \leq\frac{Ve^{-c}}{M(1-e^{-h})}. \] The fixed-alphabet conclusion is stated in \cref{cor:fixed-v}.

\subsection{Proof of \cref{thm:checkpoint-exponent}}
\label{app:proof-checkpoint-exponent}
We use the classical exact correct-decoding exponent for a finite DMC \citep{arimoto1973,dueck1979}.  Besides the limit in the main text, we use only continuity and monotonicity of $E_{\rm sc}$, its zero set $[0,\capC]$, and its recession slope one.  The last property is also visible at finite block length.  If $\mathcal X$ is the DMC output alphabet, then \[ g_t(\ell)\leq|\mathcal X|^t, \qquad P_{\rm c}^\star(\ell,t)\leq\min\{1,|\mathcal X|^t/\ell\}. \] For a deterministic decoder, the total correct mass is a sum over output words of one selected likelihood, each at most one; random decoders cannot improve the optimum.  This controls $t=o(B)$ and gives the closed perspective value $\Psi(0,k)=k$.

\paragraph{Converse over a finite time window.}
Fix $B$ and any system in the supremum defining $P_{\rm joint}^\star(B,\beta)$. Put \[ M_B=\lceil e^{\beta B}\rceil, \qquad x_{B,t}=\min\{M_B,e^Bq_t\}. \] Since $V\leq e^B$, \cref{thm:checkpoint-kraft} remains valid after replacing $\min\{M_B,Vq_t\}$ by $x_{B,t}$.  Let \(T_B=\max\left\{0,\left\lceil\frac{B-c}{h}\right\rceil\right\}. \) Using $\overline g_t(x)\leq x$, the geometric tail satisfies \[ \textstyle\frac1{M_B}\sum_{t\geq T_B}\overline g_t(x_{B,t}) \leq e^{-\beta B+o(B)}. \] The estimate absorbs the possible boundary integer.  Its exponent $\beta$ is represented by $(s,k)=(0,0)$ in the variational formula.

There are only $O(B)$ remaining times.  At each one, represent $\overline g_t(x_{B,t})$ by at most two integer support points.  Consider any sequence of resulting terms \[ \frac{\lambda_B}{M_B}g_{t_B}(\ell_B), \] including a subsequence that is exponentially largest.  Along a further subsequence, set \[
\begin{aligned}
\frac{t_B}{B}&\to s\in[0,1/h],\\
\frac1B\log\max\{1,\ell_B\}&\to k\in[0,\beta],\\
\bar k(s)&=\min\{\beta,1-h s\}.
\end{aligned}
\] The envelope mean constraint gives $\lambda_B\ell_B\leq x_{B,t_B}$ and therefore \[ \liminf_{B\to\infty}-\frac1B\log\lambda_B \geq[k-\bar k(s)]_+. \] If $s>0$, the exact DMC exponent and a monotonicity sandwich around the possibly varying rate imply \[ \liminf_{B\to\infty} -\frac1B\log P_{\rm c}^\star(\ell_B,t_B) \geq\Psi(s,k). \] If $s=0$, the output-alphabet bound gives the same conclusion.  Every envelope support term thus has exponent at least \[ \beta-k+\Psi(s,k)+[k-\bar k(s)]_+. \] For $k\leq \bar k(s)$ this is a feasible objective value.  For $k>\bar k(s)$, monotonicity of $\Psi(s,\cdot)$ makes it no smaller than $\beta-\bar k(s)+\Psi(s,\bar k(s))$, also a feasible value.  Two envelope terms, $O(B)$ integer times, and the geometric tail contribute only subexponential factors.  Uniformly over all codebooks and causal policies, \[ \liminf_{B\to\infty} -\frac1B\log P_{\rm joint}^\star(B,\beta) \geq E_{\rm sf}(\beta). \] This step explicitly handles truncation by $M$, envelope support above $Vq_t$, integer time, $t=0$, and the infinite tail.

\paragraph{Achievability by one deterministic checkpoint.}
Fix a feasible pair $(s,k)$ with $s>0$, $k\leq\beta$, and strict slack $k+h s<1$.  Set \[ t_B=\lfloor sB\rfloor, \qquad L_B=\min\{M_B,\lfloor e^{kB}\rfloor\}. \] Choose an $L_B$-message $t_B$-use DMC code attaining $P_{\rm c}^\star(L_B,t_B)$; finite alphabets make the maximum attainable. Use these as the protected branches and assign arbitrary channel inputs to the remaining branches.  Stop deterministically at $t_B$, decode only in the protected set, and pair that label with the state cell from a matching state cover.  Its vocabulary size is $V_B=L_BN_{t_B}$, where \[ \log N_{t_B}\leq c+h t_B+o(B). \] Strict slack gives $\log V_B\leq B$ eventually, and $H(\tau)=0$. The state cover reconstructs each state in its assigned cell, while source-branch independence gives exact success \[ \frac{L_B}{M_B}P_{\rm c}^\star(L_B,t_B). \] Its exponent is $\beta-k+\Psi(s,k)$.  Boundary feasible pairs are approached with vanishing strict backoff; integer floors, $c$, and the state covering overhead are $o(B)$. When $s=0$, choose $t_B\to\infty$ with $t_B=o(B)$ and use one protected branch; the state-cover index costs only $o(B)$, giving exponent $\beta$. Continuity of the closed perspective gives \[ \limsup_{B\to\infty} -\frac1B\log P_{\rm joint}^\star(B,\beta) \leq E_{\rm sf}(\beta). \] Together with the converse this proves equality.

\paragraph{Zero set and strong converse.}
Every term in the objective is nonnegative.  For $\beta>0$, it vanishes only if $k=\beta$, $\beta/s\leq\capC$, and $\beta+h s\leq1$.  Such an $s$ exists exactly when \[\textstyle \frac{\beta}{\capC}\leq\frac{1-\beta}{h}, \quad\text{equivalently}\quad \beta\leq\frac{\capC}{\capC+h}, \] with the zero-capacity case understood directly; $\beta=0$ is immediate. Conversely, below the threshold such an $s$ gives zero exponent.  Above it, continuity on the compact feasible set makes the minimum strictly positive.

\subsection{Proof of \cref{cor:payload-exponent} for the Hard Payload}
\label{app:proof-payload-exponent}
Under the hard payload constraint $V\leq e^b$, so \cref{thm:checkpoint-kraft} gives, for every policy and every law of the visible stopping time, \[ \Pp(\mathcal E,\tau=t)\leq\min\Bigl\{P_{\rm c}^\star(M_b,t),\ \frac1{M_b}\overline g_t\bigl(\min\{M_b,e^bq_t\}\bigr)\Bigr\}. \] This is the per-time bound with which the converse in the proof of \cref{thm:checkpoint-exponent} starts, with $B$ replaced by $b$. From there that converse uses the budget only through $M_B$ and $x_{B,t}=\min\{M_B,e^Bq_t\}$, so it gives $\liminf_{b\to\infty}-\frac1b\log\Pp(\mathcal E)\geq E_{\rm sf}(\beta)$ for every sequence of policies. The checkpoint that attains the exponent in that proof is deterministic, so $H(\tau)=0$ and its payload satisfies $\log V\leq b$ when $B=b$; the two bounds therefore coincide. Below the threshold with $\capC>0$, choose $r<\capC$ and $s$ with $\beta/r<s<(1-\beta)/h$, stop at $t=\lceil sb\rceil$, and send a reliable code of rate $r$ for the $M_b$ branches together with the matched cover index. The payload needs $\log M_b+c+ht+o(b)\leq(\beta+hs)b+o(b)<b$ nats for large $b$, the state is recovered, and the branch error vanishes because $\log M_b<rt$; above the threshold, the exponent is positive.

\begin{table*}[t]
\centering \small
\begin{tabularx}{0.99\textwidth}{@{}p{0.25\textwidth}X p{0.35\textwidth}@{}}
\toprule
Result & Additional structure & Guaranteed conclusion \\
\midrule
General source converse (\cref{thm:source-converse}) & Pointwise evidence rate, finite mean $\E\tau$, and almost-sure state recovery & Finite-budget bounds allowing branch--source dependence \\
Handoff window (\cref{cor:linear}) & Linear fiber decay (\cref{ass:fiber-growth}) & Ceiling and window \eqref{eq:linear-load}--\eqref{eq:mean-window} for every finite-mean policy \\
Continuous specialization (\cref{thm:mainconverse}) & Uniform $Z_0$, global small-preimage profile, and almost-sure state recovery; a convex profile for the envelope & \eqref{eq:evidencebound}--\eqref{eq:checkpointbound}; envelope \eqref{eq:timing-envelope} and, when $B>c_\epsilon$ and $\capC>0$, intersection \eqref{eq:timing-crossing} \\
Scale-aware refinement (\cref{prop:robust-overlap}) & Exact marginal and branch-conditioned fiber concentrations & Larger of the marginal and conditional lower bounds on the budget \\
Robust capacity (\cref{thm:fiber-capacity}) & $\Theta\perp\Omega$, linear fiber decay, matched covers, and reliable codes & $\beta^*_{\rm robust}=\capC/(\capC+h)$ \\
Kraft and exponent (\cref{thm:checkpoint-kraft,thm:checkpoint-exponent,cor:payload-exponent}) & Fiber decay and DMC evidence; matched covers for attainment & Per-time multiplicity bound, fixed-$V$ ceiling \eqref{cor:fixed-v}, and the exact joint-success exponent attained by a deterministic checkpoint, including policies that may fail state recovery \\
Joint capacity and instances (\cref{cor:joint-capacity,cor:fiber-instances}) & DMC evidence and matched covers & $\beta^*_{\rm robust}=\beta^*_{\rm joint}=\capC/(\capC+h)$ for lossless records, lossy Hamming records, and the unstable continuous state \\
\bottomrule
\end{tabularx}
\caption{The finite-budget converse permits dependence between the branch and the source. The capacity and exponent results use independence and matched covers.}
\label{tab:claim-hierarchy}
\end{table*}

\paragraph{Timing interfaces.} The visible, uncharged-time interface is at least as informative as either a charged-time interface or one that withholds the stopping time. The deterministic construction above transmits no timing metadata, so these interfaces have the same first-order joint capacity and success exponent. Their finite-budget optimal success probabilities may differ. With hidden timing, a predetermined checkpoint suffices for achievability; adaptive timing information can be conveyed within the payload.

\subsection{Proof of \cref{cor:joint-capacity} for the Charged Budget}
\label{app:proof-joint-capacity}
Let a sequence have budget $B_n\to\infty$, rate \[\liminf_n(\log M_n)/B_n\geq\beta>\alpha:=\capC/(\capC+h),\] and joint failure $\varepsilon_n\to0$. Choose $\alpha<\beta'<\beta''<\beta$. For each branch $\theta$, let $e_n(\theta)=\Pp(\mathcal E_n^c\mid\Theta_n=\theta)$. If $\varepsilon_n>0$, Markov's inequality shows that at least a $1-\sqrt{\varepsilon_n}$ fraction of branches satisfy $e_n(\theta)\leq\sqrt{\varepsilon_n}$; if $\varepsilon_n=0$, every branch is eligible. For all sufficiently large $n$, this set contains at least $M'_n=\lceil e^{\beta'B_n}\rceil$ branches because $\log M_n/B_n\geq\beta''$ eventually.

Restrict the source-independent DMC codebook to any $M'_n$ eligible branches and relabel them. Keep the original policy and state decoder, mapping any deleted branch output to an arbitrary retained label. The correct outputs of the receiver are unchanged, so under the uniform prior on the retained set $\mathcal R_n$ the restricted system has joint success \[ \Pp'(\mathcal E_n)\geq\frac1{M'_n}\sum_{\theta\in\mathcal R_n}\bigl(1-e_n(\theta)\bigr)\geq1-\sqrt{\varepsilon_n}, \] the same source law and causal structure, and a payload alphabet no larger than before. In particular, it satisfies the hard-payload ceiling $\log V_n'\leq\log V_n\leq B_n$, even though restriction may change $H(\tau_n)$. Since $\beta'>\alpha$, \cref{thm:checkpoint-exponent} gives $E_{\rm sf}(\beta')>0$, and \cref{cor:payload-exponent} with $b=B_n$ gives $\Pp'(\mathcal E_n)\leq e^{-B_n(E_{\rm sf}(\beta')-o(1))}\to0$, contradicting $\Pp'(\mathcal E_n)\geq1-\sqrt{\varepsilon_n}\to1$. For $\capC>0$ and every $\beta<\alpha$, the reliable-code and matching-cover construction in \cref{thm:fiber-capacity} gives vanishing joint error; for $\capC=0$, the single-branch policy achieves rate zero. Thus the supremum rate is $\alpha$; no boundary claim is required.

\begin{table}[t]
\centering
\small
\begin{tabular}{ccccc}
\toprule
$\capC$ & $\insth$ & $\beta^*$ & $t^*$ & $r_B$ \\
\midrule
0.20 & 0.32 & 0.385 & 25.96 & 0.346 \\
0.55 & 0.10 & 0.846 & 20.77 & 0.762 \\
0.55 & 0.32 & 0.632 & 15.52 & 0.569 \\
0.55 & 0.80 & 0.407 & 10.00 & 0.367 \\
1.00 & 0.32 & 0.758 & 10.23 & 0.682 \\
\bottomrule
\end{tabular}
\caption{One-factor sensitivity at $B=15$ and $c=1.5$; $r_B=A_{\rm conv,max}/B$ is the converse-load bound normalized by total budget.}
\label{tab:capacity-sensitivity}
\end{table}

\subsection{Proof of \cref{cor:fiber-instances} for the Record Sources}
\label{app:proof-hamming-stream}
Case~(i) is immediate: each fiber is a single prefix of mass $1/(N_0K^t)$, so $\Lambda_t=\log N_0+t\log K$, and the prefix itself is a causal index with $N_t=N_0K^t$.  Case~(iii) is proved in \cref{app:proof-capacity}.  For case~(ii) with $0<D<1-1/K$, the normalized Hamming-ball volume is \[ \textstyle q_t=\Pp\!\left\{\operatorname{Bin}\!\left(t,\frac{K-1}{K}\right)\leq\lfloor Dt\rfloor\right\}. \] The Chernoff bound gives $q_t\leq e^{-tD_{\rm KL}(D\Vert(K-1)/K)}=e^{-th_D}$, and the method of types (or Stirling's formula for the largest term) gives $-\log q_t=th_D+O(\log(t+1))$. For $D=0$, $q_t=K^{-t}$ directly.

Choose $N_t=\lceil(t\log K+1)/q_t\rceil$ reconstruction centers independently and uniformly from $[K]^t$. A fixed source sequence is uncovered with probability $(1-q_t)^{N_t}\leq e^{-N_tq_t}$. A union bound over the $K^t$ sequences gives \[ \Pp(\text{some sequence is uncovered})\leq K^te^{-N_tq_t}\leq e^{-1}<1. \] Hence a deterministic covering codebook exists. Assign each prefix to its first covering center; the resulting index is a function of $J^t$ alone and its reconstruction has Hamming distortion at most $\lfloor Dt\rfloor$. Moreover, \[ \log N_t\leq-\log q_t+O(\log(t+1))=th_D+O(\log(t+1)), \] which matches the source-fiber exponent and verifies the causal-cover condition. Thus the lossy stream satisfies the assumptions used in the capacity and exponent results.

\subsection{Proof of \cref{thm:capacity} for the Unstable State}
\label{app:proof-capacity}
For $Z_t=a^tZ_0$ with $Z_0\sim\mathrm U[-R,R]^d$, the geometric check in \cref{app:geometry} with $D_t=a^tI_d$ bounds the volume of every fiber by $(2\epsilon)^da^{-dt}$.  Dividing by $(2R)^d$ gives $q_t\leq e^{-c_\epsilon-ht}$ with $h=d\log a$, so \cref{ass:fiber-growth} holds.  For \cref{ass:matched-covers}, partition $[-Ra^t,Ra^t]$ into $\nu_t=\lceil Ra^t/\epsilon\rceil$ intervals of length at most $2\epsilon$ and use the products of their midpoints as centers.  The cell index of $Z_t$ is $\sigma(Z_0)$-measurable, every point lies within $\epsilon$ of its center in $\ell_\infty$, and $N_t=\nu_t^d$ satisfies
\begin{equation}
\begin{aligned}
0\leq\log N_t-(c_\epsilon+ht)
&\textstyle=d\log\frac{\lceil Ra^t/\epsilon\rceil}{Ra^t/\epsilon}\\
&\textstyle\leq d\log\Bigl(1+\frac{\epsilon}{Ra^t}\Bigr)=o(1).
\end{aligned}
\label{eq:quantizer-rounding}
\end{equation}
Since $Z_0$ is independent of $\Theta$ and of the evidence, \cref{thm:fiber-capacity,thm:checkpoint-exponent} and \cref{cor:payload-exponent,cor:joint-capacity} give the stated capacities and exponent.

\section{Finite-Budget Bounds and Handoff Times}
\label{app:main-support}

\subsection{Assumptions for the Main Results}
\label{app:claim-hierarchy}

\Cref{tab:claim-hierarchy} lists the assumptions for each result. The finite-budget converse applies to general dynamics. Linear fiber decay gives the handoff window, and matched covers allow a fixed-time checkpoint to attain the capacity and exponent under the stated channel assumptions.

\begin{table}[t]
\centering
\footnotesize
\resizebox{0.685\columnwidth}{!}{\begin{tabular}{cccc}
\toprule
$A$ & Continuous window & $\mathcal I_A$ & Reserve \\
\midrule
$6.00$ & $[10.91,23.44]$ & $11{:}23$ & $2.38$ \\
$7.00$ & $[12.73,20.31]$ & $13{:}20$ & $1.38$ \\
$8.00$ & $[14.55,17.19]$ & $15{:}17$ & $0.38$ \\
$8.30$ & $[15.09,16.25]$ & $\{16\}$ & $0.08$ \\
$8.38$ & $[15.24,16.00]$ & $\{16\}$ & $0.00$ \\
$8.50$ & $[15.45,15.63]$ & $\varnothing$ & --- \\
\bottomrule
\end{tabular}}
\caption{Integer handoff times allowed by the converse at the reference parameters. Here $\mathcal I_A$ contains the integers in the continuous window. The notation
$a{:}b$ denotes all integers from $a$ through $b$. We write $m_{\rm ev}(t;A)=\capC t-A$ and $m_{\rm state}(t;A)=B-c-A-\insth t$; reserve is $\max_{t\in\mathbb N_0}\min\{m_{\rm ev}(t;A),m_{\rm state}(t;A)\}$ when nonnegative.}
\label{tab:integer-audit}
\end{table}

\subsection{Reference Window and Sensitivity}
\label{app:reference-window}
\Cref{fig:capacity}a illustrates the crossover of the two converse constraints in the linear model. Before the intersection, accumulated evidence $\capC t$ is active; afterward, the residual allowance $B-c-\insth t$ decreases with time. The maximum converse load is $A_{\rm conv,max}=\frac{\capC}{\capC+\insth}(B-c)$ nats, attained at the envelope intersection; it is a converse bound, not an exact finite-code capacity. Across the plotted parameter variations, $A_{\rm conv,max}/(B-c)=\capC/(\capC+\insth)=\beta^*_{\rm robust}=\beta^*_{\rm joint}$ under the matched DMC assumptions (\Cref{fig:capacity}b).

Increasing $\capC$ relaxes the evidence-side constraint, while increasing $\insth$ tightens the synchronization-side constraint; both move the intersection earlier, although only the former expands the necessary mean-time interval (\Cref{tab:capacity-sensitivity}). For the reference parameters, $t^*=15.52$ and the continuous converse load is $8.53$ nats. At target $A=8$, the necessary mean-time interval is $[14.55,17.19]$, leaving deterministic integer candidates $t\in\{15,16,17\}$. The integer envelope reaches $8.38$ nats, $0.15$ nats below the continuous bound and within the $0.275$-nat analytical gap of \Cref{lem:integer-intersection} (\Cref{tab:integer-audit}). These are converse certificates, not finite-budget achievability claims.

\subsection{Continuous versus Integer Checkpoint Intersections}
\label{app:integer-intersections}

The envelope maximizes a continuous relaxation even though deterministic checkpoints use integer times.  In the linear case the relaxation error is uniformly bounded.

\begin{lemma}[Integer loss at the linear intersection]
\label[lemma]{lem:integer-intersection}
Let $\capC,\insth>0$ and $\Delta=B-c_\epsilon\geq0$.  Define \( m(t)=\min\{\capC t,\Delta-\insth t\}. \) Then set \( G_{\mathbb R}=\sup_{t\geq0}m(t),~ G_{\mathbb N}=\max_{t\in\mathbb N_0}m(t). \) Then 
\[G_{\mathbb R} =\frac{\capC}{\capC+\insth}\Delta \quad\text{and}\quad 0\leq G_{\mathbb R}-G_{\mathbb N} \leq\frac12\max\{\capC,\insth\}. \]
\end{lemma}

\begin{proof}
The two affine lines intersect at \( t^*=\frac{\Delta}{\capC+\insth}\geq0. \) Below $t^*$ the minimum is $\capC t$; above $t^*$ it is $\Delta-\insth t$.  Hence the continuous maximum is attained at $t^*$ and has the stated value. 

Choose a nearest nonnegative integer $k$ to $t^*$.  Because $t^*\geq0$, it can be chosen with $|k-t^*|\leq1/2$.  If $k\leq t^*$, then \[ G_{\mathbb R}-\min\{\capC k,\Delta-\insth k\} =\capC(t^*-k) \leq\capC/2. \] If $k\geq t^*$, the corresponding loss is \( \insth(k-t^*)\leq\insth/2. \) Since $G_{\mathbb N}$ is at least the value at this $k$ and cannot exceed the continuous supremum, both inequalities follow.
\end{proof}

This lemma quantifies only the optimization of the converse envelope.  It does not turn an arbitrary nonlinear checkpoint model into an achievable integer code.  In the matched DMC model, the product construction supplies achievability and its $O(1)$ block-length loss vanishes after division by an unbounded budget.  The expected time of an adaptive policy may itself be noninteger, so Jensen's converse evaluates $\chiF$ at a real mean without any rounding.

\section{Simulation Protocol}
\label{app:simulations}

This section specifies the simulations of Section~\ref{sec:experiments}.

\subsection{Simulation Model and Estimator}
\label{app:simulation-estimator}

The lossless source keeps the seven-bit records $J_1,\ldots,J_t$ exactly, so $q_t=2^{-7t}$, and the record list is its own cover. The lossy source applies the Hamming criterion of case (ii) record by record: a reconstruction is valid if each record is within Hamming distance one of the true record. Its fibers are products of radius-one balls in $\{0,1\}^7$, so $q_t=2^{-4t}$, and the perfect Hamming (7,4) code gives a cover with $N_t=2^{4t}$. For the unstable source, a grid of $(4\cdot3^t)^2$ cells gives $N_t=16\cdot9^t=1/q_t$. All three sources are independent of the branch and the evidence and satisfy \cref{ass:fiber-growth,ass:matched-covers} with equality.

Let $\Theta$ be uniform on $\{0,1\}^m$. Channel use $i$ carries $\langle\mathbf v_i,\Theta\rangle$ modulo $2$ through a binary erasure channel with erasure probability $p=1/2$; the vectors $\mathbf v_i$ are independent and uniform on $\{0,1\}^m$, and the trials of one batch of 500 share them. A time step has $n_e=8$ uses, so a checkpoint at time $t$ sees $n=n_et$ of them, of which $n'$ are unerased. 
Let $O_j$ be the set of $2^j$ branches whose last $m-j$ bits are zero, and let $\mathrm{rk}_j$ be the rank of the $j\times n'$ matrix formed by the first $j$ coordinates of the unerased vectors. The sender sends the first $j$ bits of a uniformly random element of $O_j$ consistent with the outputs, if one exists, and the receiver sets the remaining bits to zero.

\begin{table}[t]
\centering \footnotesize
\begin{tabular}{@{}rcccccc@{}}
\toprule
& \multicolumn{2}{c}{Lossless} & \multicolumn{2}{c}{Lossy} & \multicolumn{2}{c}{Unstable} \\
\cmidrule(lr){2-3}\cmidrule(lr){4-5}\cmidrule(l){6-7}
$B$ & $\widehat m$ & $m_{\rm conv}$ & $\widehat m$ & $m_{\rm conv}$ & $\widehat m$ & $m_{\rm conv}$ \\
\midrule
64 & 22 & 23 & 32 & 33 & 32 & 34 \\
128 & 44 & 47 & 64 & 65 & 68 & 71 \\
256 & 92 & 95 & 128 & 130 & 140 & 143 \\
512 & 184 & 190 & 256 & 260 & 282 & 288 \\
1024 & 372 & 380 & 512 & 520 & 568 & 576 \\
\midrule
$\beta^*(B-c)$ & \multicolumn{2}{c}{372.4} & \multicolumn{2}{c}{512.0} & \multicolumn{2}{c}{569.0} \\
\bottomrule
\end{tabular}
\caption{Largest $m$ with measured joint success at least $1/2$ ($\widehat m$) and the converse threshold ($m_{\rm conv}$). The last row is the capacity point at $B=1024$.}
\label{tab:sim-thresholds}
\end{table}

\begin{lemma}[Conditional success]
\label[lemma]{lem:sim-conditional}
Given the code and the erasure pattern, a checkpoint whose cover index fits in the payload succeeds jointly with probability $2^{\mathrm{rk}_j-m}$.
\end{lemma}

\begin{proof}
Joint success requires $\Theta\in O_j$, an event of probability $2^{j-m}$ that is independent of the code and the erasures. Given $\Theta\in O_j$, the outputs depend on $\Theta$ only through its first $j$ coordinates, the elements of $O_j$ consistent with them form a coset of a subspace of dimension $j-\mathrm{rk}_j$, and the sender's uniform choice equals $\Theta$ with probability $2^{\mathrm{rk}_j-j}$. The cover index yields a valid state.
\end{proof}

Gaussian elimination with lowest-set-bit pivots yields $\mathrm{rk}_j$ for every $j$ at once, as the number of pivots below $j$. The estimator averages $2^{\mathrm{rk}_j-m}$ over trials in which each use is unerased with probability \[ \xi=\min\bigl\{\max\{j/n,\,1-p\},\ 2(1-p)/(2-p)\bigr\}, \] or $\xi=1-p$ if $n=0$, and it weights each trial by the likelihood ratio $((1-p)/\xi)^{n'}(p/(1-\xi))^{n-n'}$. Both steps are unbiased; $\xi=1-p$ is plain Monte Carlo. The $95\%$ intervals are normal intervals computed from the $n_b$ batch means. If every trial of a cell returns the same value, this interval has zero width. In all such cells the common value $\widehat P$ is also the largest value a trial can return, so the success falls short of $\widehat P$ only through trials with smaller values. None occurred in any of the $n_b$ independent batches, and the exact binomial bound for this event gives the interval $[0.025^{1/n_b}\widehat P,\widehat P]$. When the state does not fit even without branch bits, the payload stores the cover index for a fraction $2^B/N_t$ of the sources and the branch is guessed.

\paragraph{Checks.}
We compared the estimator with the exact ensemble average of $2^{\mathrm{rk}_j-m}$, computed from the Markov chain of the rank, in twelve configurations with $m$ up to $300$ and $n$ up to $700$. All twelve agree within the $95\%$ intervals, whereas plain Monte Carlo underestimates the rarest of these values by up to $3.8$ bits. In six configurations with $m\leq48$, the actual decoder, with sampled $\Theta$, observed parities, and back-substitution with random free bits, agrees with the same values within $|z|\leq1.30$ over $2\times10^5$ trials each. In $184{,}000$ trials over the $92$ pairs of source and time with $N_t\leq2^B$ at $B=128$ and $m=32$, the reconstruction from the unpacked payload met the success relation in every trial: exact records, at most one bit error per record, and $\|\widehat Z-Z_t\|_\infty\leq\epsilon$ in exact rational arithmetic.

\subsection{Evaluating the Theory for the Erasure Channel}
\label{app:simulation-bound}

The channel $W$ of \cref{ass:matched-dmc} is one time step, that is, $n_e$ uses of the binary erasure channel, so $P_{\rm c}^\star(\ell,t)$ refers to codes with $n=n_et$ erasure-channel uses.

\begin{lemma}[Counting bound]
\label[lemma]{lem:bec-counting}
Every $\ell$-message code with $n$ uses of a binary erasure channel with erasure probability $p$ has average correct-decoding probability at most $\E\min\{1,2^{n'}/\ell\}$, where $n'\sim\mathrm{Bin}(n,1-p)$ is the number of unerased uses.
\end{lemma}

\begin{table}[t]
\centering \small
\begin{tabular}{@{}rcccccc@{}}
\toprule
& \multicolumn{2}{c}{Lossless} & \multicolumn{2}{c}{Lossy} & \multicolumn{2}{c}{Unstable} \\
\cmidrule(lr){2-3}\cmidrule(lr){4-5}\cmidrule(l){6-7}
$\varrho$ & $E_{\rm sf}$ & $\widehat E$ & $E_{\rm sf}$ & $\widehat E$ & $E_{\rm sf}$ & $\widehat E$ \\
\midrule
1.1 & 0.014 & 0.019 & 0.031 & 0.036 & 0.038 & 0.049 \\
1.2 & 0.048 & 0.053 & 0.080 & 0.085 & 0.095 & 0.105 \\
1.3 & 0.086 & 0.090 & 0.131 & 0.135 & 0.149 & 0.160 \\
1.5 & 0.158 & 0.162 & 0.230 & 0.235 & 0.261 & 0.271 \\
1.75 & 0.250 & 0.254 & 0.355 & 0.360 & 0.401 & 0.412 \\
2 & 0.339 & 0.344 & -- & -- & -- & -- \\
\bottomrule
\end{tabular}
\caption{Exponent $E_{\rm sf}(\beta)$ at $\beta=m/B$ and measured exponent $\widehat E=-\log_2\widehat P/B$ at $B=512$, for the nominal ratios $\varrho$ with $m=\mathrm{round}(\varrho\beta^*B)<B$.}
\label{tab:sim-exponents}
\end{table}

\begin{proof}
Given the erasure pattern, the output is a function of the message that takes at most $2^{n'}$ values, and a decoder is correct for at most one message per output value.
\end{proof}

The map $\ell\mapsto\E\min\{\ell,2^{n'}\}$ is concave and dominates $\ell P_{\rm c}^\star(\ell,t)$ for $n=n_et$, and hence also its least concave majorant. With $q_t=2^{-c-ht}$ for the three sources, \cref{thm:checkpoint-kraft} therefore gives, for every policy and time,
\begin{equation}
\Pp(\mathcal E,\tau=t)\leq\overline P_t:=2^{-m}\,\E\min\{2^m,2^Bq_t,2^{n'_t}\},
\label{eq:sim-bound}
\end{equation}
where $n'_t\sim\mathrm{Bin}(n_et,1-p)$, and $\Pp(\mathcal E)\leq\sum_t\overline P_t$ for adaptive policies. For $\ell=2^m$, random linear codes attain at least $0.288$ times the counting bound, because a uniform $m\times n'$ binary matrix has rank $\min\{m,n'\}$ with probability at least $\prod_{i\geq1}(1-2^{-i})>0.288$. The correct-decoding exponent of one erasure-channel use, in bits, is therefore \[E_{\rm BEC}(r)=\min_{0\leq x\leq1}\bigl\{D(x\,\|\,1-p)+[r-x]_+\bigr\}, \] with $D$ the binary divergence in bits, and the exponent of one step is $E_{\rm sc}(r)=n_eE_{\rm BEC}(r/n_e)$ for $r$ in bits per step. Define $\Psi$ from this $E_{\rm sc}$ as in Section~\ref{sec:exponent}, with $h$ in bits per step and $s$ in steps per budget bit. The slope of $E_{\rm sc}$ is at most one, so the optimal $k$ in the definition of $E_{\rm sf}$ is $\min\{\beta,1-hs\}$. Since $E_{\rm sc}$ is convex and vanishes at zero rate, the objective is nonincreasing in $s$ while $k=\beta$, and for $\beta^*<\beta<1$ \[ E_{\rm sf}(\beta)=\beta-1+\min_{(1-\beta)/h\leq s\leq1/h}\bigl\{hs+\Psi(s,1-hs)\bigr\}. \] We evaluate this minimum on a grid of $2\times10^5$ points.

\subsection{Simulation Grid and Results}

The grid has four parts. The first fixes $B=128$ and $m=32$ and covers every time until the bound falls below $2^{-40}$ after $t_m$, with $10^5$ trials per cell. The second fixes $B=128$ and covers every even $m$ up to four above the converse threshold and every time up to $t_m+1$, with $2\times10^4$ trials of plain Monte Carlo. The third covers $B\in\{64,128,256,512,1024\}$ and $m$ from $12$ below to $1$ above the converse threshold, with $4\times10^4$ trials of plain Monte Carlo. The fourth covers $B\in\{128,256,512\}$ and $m=\mathrm{round}(\varrho\beta^*B)<B$ for the nominal ratios $\varrho\in\{1,1.1,1.2,1.3,1.5,1.75,2\}$, with $2\times10^4$ trials. In the last two parts the handoff time maximizes $\overline P_t$. The $2{,}680$ cells took about six minutes on 15 CPU cores.

\Cref{tab:sim-thresholds,tab:sim-exponents} list the measured thresholds and exponents. At $B=128$ and $m=32$, the windows of \cref{cor:linear} for $\delta=0.1$ are $[7.1,14.2]$, $[7.1,24.9]$, and $[7.1,30.2]$ for the three sources, and joint success exceeds $0.9$ from time 10 to $t_m=13$, 24, and 29. The measurements lie at most $0.31$ bits below $\overline P_t$ for the records, where the random code loses rank, and $0.90$ bits for the unstable source, where $\lfloor B-c-ht\rfloor$ discards up to one bit. Over all even $m$, the largest $m$ with joint success at least $0.9$ is 40, 60, and 64, against capacity points $\beta^*(B-c)=46.5$, $64$, and $69.2$. From $B=256$ on, the converse threshold lies above $\beta^*$ by at most $0.008$; with the largest term of $\sum_t\overline P_t$ alone it would lie at most $0.001$ above $\beta^*$. In 11 of the 210 cells of the third part, all within four bits of $\widehat m$, the maximizer of $\overline P_t$ is $t_m+1$, where $j<m$ caps joint success at $1/2$. Two of these cells lie just below $\widehat m$ for the unstable source, so joint success is not monotone in $m$ there; $\widehat m$ is the largest $m$ with joint success at least $1/2$, and at every $\widehat m$ the handoff time is $t_m$. 
At $B=512$, loads from about $1.2\beta^*$ to $2\beta^*$ use handoff times 43, 59, and 66, close to the exponent-minimizing times $s^*B=43.3,59.1,66.0$.

\section*{Supplementary Statement on AI Usage}
During the preparation of this paper, we used LLMs to assist with language polishing, simulation code development, literature searches, and the reorganization and checking of our original proofs, which were longer and more complex than those presented here. The authors independently wrote the initial draft, conceived the research idea, and carried out the core theoretical derivations without assistance from these tools. The authors reviewed and verified the final content and welcome corrections to any remaining errors or omissions.

\end{document}